\documentclass[11pt]{article}

\usepackage[margin=1in]{geometry}
\usepackage{amsmath,amssymb,amsthm,mathtools}
\usepackage[shortlabels]{enumitem}
\usepackage{booktabs}
\usepackage{array}
\usepackage{xcolor}
\usepackage[colorlinks=true,linkcolor=blue!50!black,citecolor=green!40!black,urlcolor=blue!50!black]{hyperref}

\theoremstyle{plain}
\newtheorem{theorem}{Theorem}[section]
\newtheorem{proposition}[theorem]{Proposition}
\newtheorem{lemma}[theorem]{Lemma}

\newtheorem{fact}[theorem]{Fact}
\theoremstyle{definition}
\newtheorem{definition}[theorem]{Definition}

\newtheorem{algo}[theorem]{Algorithm}
\newtheorem{example}[theorem]{Example}
\theoremstyle{remark}
\newtheorem{remark}[theorem]{Remark}

\newcommand{\Z}{\mathbb{Z}}
\newcommand{\F}{\mathbb{F}}
\newcommand{\Fp}{\mathbb{F}_p}
\newcommand{\cP}{\mathcal{P}}
\newcommand{\Ht}{\widetilde{H}}
\newcommand{\ket}[1]{\lvert #1\rangle}
\newcommand{\bra}[1]{\langle #1\rvert}
\newcommand{\braket}[2]{\langle #1\vert #2\rangle}
\newcommand{\Gam}{\Gamma}
\newcommand{\Fun}{\mathrm{Fun}}
\newcommand{\SDE}{\mathrm{SDE}}
\DeclareMathOperator{\Hom}{Hom}
\DeclareMathOperator{\poly}{poly}

\title{Polynomial sequences and hidden subgroups in nilpotent groups}
\author{
  Muhammad Imran\textsuperscript{1,2}\thanks{Supported by EPSRC through grant number EP/V011324/1.}
  \qquad
  Jasper Sands\textsuperscript{3}\\[1em]
  \small \textsuperscript{1}CISITS Lab, Universitas Indonesia\\
  \small \textsuperscript{2}School of Computer Science, University of Birmingham\\
  \small \textsuperscript{3}Department of Computer Science, Columbia University
}
\date{\today}

\begin{document}

\maketitle

\begin{abstract}
We give an exact polynomial-time quantum algorithm for the hidden subgroup problem in uniquely encoded black-box nilpotent groups of any fixed class $c$. The prime divisors of the group order are supplied and may be arbitrarily large. We assume exact Fourier transforms modulo these primes and unitary access to a purification of the subgroup state and to the inverse of the preparation circuit.
For a Sylow $p$-subgroup $G$ with $p>c$, we lift the hidden subgroup $H$ to the group $\cP(G)$ of polynomial sequences with Taylor coefficients in the lower central series. Evaluation at $1,\dots,c$ gives a source for the subgroup of sequences with values in $H$. Dilations of the argument preserve this subgroup and act as scalars on elementary abelian layers of $\cP(G)$. The deterministic diagonal-equation algorithm of Ivanyos and Santha supplies weights that cancel the corresponding characters coherently. This gives an exact procedure for computing $HG'$. When its exponent divides $p^e$ for fixed $e$, at most $c$ successive computations of this type recover $H$. For arbitrary exponents we use semi-elementary sections, give an exact normalizer algorithm for black-box $p$-groups, and correct the construction of the required order-$p$ layer in the earlier reduction. For $p\le c$ we use the bounded-prime algorithm of Imran and Ivanyos.

\end{abstract}

\section{Introduction}

\subsection{The hidden subgroup problem}
In the hidden subgroup problem (HSP) over a finite group $G$ we are given a function $f$ on $G$ that is constant on the left cosets of an unknown subgroup $H\le G$ and takes different values on different cosets, and the task is to find generators of $H$. Simon's algorithm \cite{Simon97} and Shor's algorithms for factoring and discrete logarithms \cite{Shor97} solve instances of the problem in abelian groups, and Kitaev \cite{Kitaev95} showed that the HSP in every finite abelian group can be solved in quantum polynomial time. Many problems of cryptographic interest can be phrased as hidden subgroup problems in non-commutative groups; for instance, graph isomorphism reduces to the HSP in symmetric groups, and certain lattice problems reduce to the HSP in dihedral groups \cite{Regev04}. We refer to the surveys \cite{Lomont04,ChildsvanDam10} for background.

For general finite groups, Ettinger, H{\o}yer and Knill \cite{EHK04} showed that the query complexity of the HSP is polynomial in $\log|G|$, but their algorithm uses exponential time. Efficient algorithms are known for normal hidden subgroups in groups with efficient Fourier transforms \cite{HRTS03}, for groups that are close to abelian in various senses \cite{GSVV04,RoettelerBeth98,IMS03}, for affine groups and related groups via strong Fourier sampling \cite{MRRS07}, for hidden parabolic subgroups of general linear groups over finite fields and over finite chain rings \cite{decker2014efficient,imran2026hidden}, for certain semidirect products \cite{BCvD05,DHIS14,IS17}, for extraspecial groups and nilpotent groups of class two \cite{ISS07,ISS12}, and for solvable groups whose commutator subgroup is smoothly solvable, for instance of bounded derived length and bounded exponent \cite{FIMSS14}. For the dihedral groups Kuperberg gave a subexponential algorithm \cite{Kuperberg05}. Watrous \cite{Watrous01} gave efficient quantum algorithms for several problems in solvable groups that we use as subroutines.

\subsection{Exact algorithms and related results for nilpotent groups}
A quantum algorithm is \emph{exact} if it returns a correct answer with probability one. Exact algorithms are counterparts of deterministic classical algorithms; without the final measurement they can be used as subroutines of larger unitary procedures, and they introduce no error of their own. Exact polynomial-time algorithms for Simon's problem were given by Brassard and H{\o}yer \cite{BrassardHoyer97}, and with optimal query complexity by Cai and Qiu \cite{CaiQiu18}, Bonnetain \cite{Bonnetain21} and Wu et al.~\cite{WQTLC22}. Mosca and Zalka \cite{MoscaZalka} gave an exact algorithm for discrete logarithms in cyclic groups of known order, and Imran and Ivanyos \cite{ImranIvanyos22} gave an exact polynomial-time algorithm for the HSP in finite abelian groups, assuming that the prime divisors of the group order are known; these results are also presented in \cite{imran2024hidden}. Exact quantum algorithms are also known for splitting finite algebras over finite fields, in particular for the splitting step of Berlekamp's polynomial factorization algorithm \cite{imran2026exact}. 

For nilpotent groups, the HSP is solved in polynomial time for class two by Ivanyos, Sanselme and Santha \cite{ISS12}, with arbitrary prime divisors of the order; the method twists right multiplications by automorphisms of the group that almost preserve the hidden subgroup. Friedl et al.~\cite[Theorem~4.16]{FIMSS14} solve the problem in solvable groups whose commutator subgroup $G'$ is \emph{smoothly solvable}: $G'$ has bounded derived length, and every factor of its derived series has a subgroup of bounded exponent and of index polynomial in $\log|G|$. No condition is imposed on $G/G'$. For nilpotent groups of bounded class this covers, in particular, the case where $G'$ has bounded exponent and the case where every derived factor of $G'$ has order polynomial in $\log|G|$. For a Sylow $p$-subgroup with $p$ exceeding the exponent bound, only the second case applies, so groups such as $\mathrm{UT}_4(\Fp)$ with $p$ large, where $|G'|=p^3$ while $|G|=p^6$, are not covered. Imran and Ivanyos \cite{ImranIvanyos24} gave an exact polynomial-time algorithm for nilpotent groups of bounded class whose order has only bounded prime factors. Ivanyos and Santha \cite{IS17}, building on \cite{BCvD05,DHIS14}, solve the HSP for a natural family of hidden subgroups in the semidirect products $\Fp\ltimes\Fp^m$ of bounded class with arbitrary $p$; these groups admit automorphisms that scale the central characters, and the algorithm cancels characters with weights that are powers of a fixed degree, found by solving systems of diagonal equations. Table~\ref{tab:known} summarizes the results most relevant here.

For a family of fixed-class groups closed under subgroups and quotients, Ivanyos, Sanselme and Santha \cite[Theorem~2]{ISS12} reduce the HSP to exponent-$p$ groups with hidden subgroup trivial or of order $p$. Their quantum solution of the reduced problem uses the class-two structure. Imran and Ivanyos \cite{ImranIvanyos24} instead reduce to computing $HG'$ in semi-elementary sections and solve that problem exactly for bounded primes. We extend this latter approach to arbitrary supplied primes using a polynomial-sequence lift and an exact weighted conversion.

\begin{table}[ht]
\centering
\footnotesize
\begin{tabular}{@{}>{\raggedright\arraybackslash}p{0.39\linewidth}>{\raggedright\arraybackslash}p{0.22\linewidth}>{\raggedright\arraybackslash}p{0.18\linewidth}l@{}}
\toprule
Groups & Primes dividing $|G|$ & Guarantee & Reference \\
\midrule
abelian & arbitrary & bounded error / exact & \cite{Kitaev95} / \cite{ImranIvanyos22} \\
nilpotent, class $2$ & arbitrary & bounded error & \cite{ISS12} \\
solvable, $G'$ smoothly solvable (e.g.\ of bounded exponent and derived length) & bounded (or $\poly(\log|G|)$ derived factors) for $G'$, arbitrary for $G/G'$ & bounded error & \cite{FIMSS14} \\
$\Fp\ltimes\Fp^m$, bounded class${}^{*}$ & arbitrary & bounded error & \cite{IS17} \\
black-box nilpotent, bounded class & bounded & exact & \cite{ImranIvanyos24} \\
black-box nilpotent, bounded class & arbitrary (supplied) & exact & this paper \\
\bottomrule
\end{tabular}
\caption{Polynomial-time algorithms for the HSP in nilpotent groups and related classes. All rows concern arbitrary hidden subgroups except the one marked ${}^{*}$, which concerns a specific family of hidden subgroups. The exact algorithms assume that the prime divisors of $|G|$ are supplied and that exact Fourier transforms modulo these primes are available.}\label{tab:known}
\end{table}

The homogenization step of our approach was inspired by an AI-produced manuscript \cite{Sands26}, generated within the Quantum Algorithm Search Project by Jasper Sands. That manuscript uses a graded Lie-algebraic (Rees) cover for Lazard $p$-groups of fixed class. We do not rely on any result, proof or algorithm from \cite{Sands26}, and we have not verified its claims. The construction here works directly in the group $\cP(G)$ of polynomial sequences; it does not use the Lazard correspondence or the Baker--Campbell--Hausdorff formula, and applies to black-box $p$-groups of arbitrary exponent. All proofs in this paper are self-contained.

\subsection{The obstacle: binary weights}
The method of \cite{ImranIvanyos24} reduces the problem to computing $HG'$ in certain semi-elementary sections, and computes $HG'$ by transporting coset states through a central series. If $Z\cong \Fp^d$ is an elementary abelian central subgroup of rank $d$, the quantum Fourier transform over $Z$ attaches to each coset state a character label $\mathbf y\in\Fp^d$. The labels of several copies are canceled by right-multiplying the copies in a subsequence $J$ by a common group element; this works exactly when $\sum_{j\in J}\mathbf y_j=0$. The weights are thus restricted to $\{0,1\}$, and the method needs an algorithm that finds zero-sum subsequences of polynomially many vectors of $\Fp^d$. By Olson's theorem \cite{Olson69}, $d(p-1)+1$ vectors always contain such a subsequence, but finding one efficiently is another matter. For bounded $p$, an algorithm from $p^{O(p\log^2p)}d^{O(p\log p)}$ vectors is given in \cite{ImranIvanyos24}. For $p=3$, their bound is $(d+1)^2$, Claim~1 of the nil-2 group algorithm \cite{ISS12} implies the sufficient threshold $(d+1)(d+2)/2$, and Kothari, O'Donnell and Wu \cite{KOW26} give a deterministic worst-case algorithm with threshold $d^2/3+O(d\log d)$.

For unbounded $p$, the obstruction already occurs in dimension one. A sequence consisting of copies of $1\in\Fp$ has no nonempty zero-sum subsequence until its length reaches $p$. Thus a conversion that must succeed on every label tuple using only binary weights can require exponentially many copies in $\log p$. A similar dependence on $p$ appears in the hidden translation algorithm for $\Fp^d$ of \cite[Theorem~3.5]{FIMSS14}, which uses $O(p(d+p)^{p-1})$ queries. On random inputs, binary cancellation is also a constrained short integer solution problem related to the lattice problems studied in \cite{Ajtai96,MicciancioPeikert13,CLZ22,KOW26}.

If instead there were automorphisms $\delta_s$ $(s\in\Fp^\times)$ of $G$ that preserve $H$ and act on $Z$ as multiplication by $s^r$ for some fixed integer $r\ge1$, the copies could be multiplied by the twisted elements $\delta_{s_j}(x)$, and the cancellation condition would become $\sum_js_j^r\mathbf y_j=0$ with arbitrary $s_j\in\Fp$. This is a system of diagonal equations of degree $r$, which can be solved deterministically from polynomially many vectors for fixed $r$ by the algorithm of Ivanyos and Santha \cite{IS17}. In class two, automorphisms of this type are available after a correction of the hidden subgroup \cite{ISS12}, and in the groups $\Fp\ltimes\Fp^m$ they come from a grading \cite{IS17}. In general nilpotent groups of higher class, however, no automorphisms that nearly preserve the hidden subgroup need exist \cite[Section~1]{ImranIvanyos24}.

\subsection{The idea: change the group}
We replace $G$ by a larger group in which such automorphisms exist for every hidden subgroup. Let $p>c$, where $c$ bounds the class, and let $N$ be a power of $p$ with $x^N=1$ for all $x\in G$. Consider the sequences
\[
u(n)=g_1^{\binom n1}g_2^{\binom n2}\cdots g_c^{\binom nc}\qquad (n\in\Z/N\Z,\ g_i\in\gamma_i(G)).
\]
Here $\gamma_1(G)=G$ and $\gamma_{i+1}(G)=[\gamma_i(G),G]$ is the lower central series of $G$. By a theorem of Lazard and Leibman \cite{Lazard54,Leibman02} these sequences form a group $\cP(G)$ under pointwise multiplication; polynomial sequences of this kind are a basic tool in ergodic theory and additive combinatorics \cite{GreenTao12,HostKra18}. The group $\cP(G)$ has order $\prod_{i=1}^c|\gamma_i(G)|\le|G|^c$, so for fixed class it is only polynomially larger than $G$. For a subgroup $H\le G$ let $\Ht$ be the set of sequences in $\cP(G)$ whose values all lie in $H$. Then:
\begin{itemize}[leftmargin=2em]
\item the dilation $\delta_\theta u(n)=u(\theta n)$, $\theta\in(\Z/N\Z)^\times$, is an automorphism of $\cP(G)$, and it preserves $\Ht$ because it only permutes the values of $u$;
\item a sequence lies in $\Ht$ as soon as its values at $1,\dots,c$ lie in $H$, so a hiding function for $\Ht$ is evaluated with $c$ queries to $f$;
\item $\cP(G)$ has a central series, defined by the depth of the values in the lower central series of $G$, whose layers split into explicit pieces on which $\delta_\theta$ acts as multiplication by $\theta^r$, $1\le r\le c$;
\item the top quotient of this series is isomorphic to $G/G'$, and the image of $\Ht$ there is $HG'/G'$.
\end{itemize}
Transporting copies of the coset state of $\Ht$ down this series with weights $s_j^r$ yields copies of the coset state of $HG'$. This conversion does not require $\Ht$ to be normal or to intersect the central layers trivially, neither of which holds in general. For the Heisenberg group over $\Fp$, for example, $\cP(G)$ has order $p^4$, there are two transport steps, with weights $s$ and $s^2$, requiring two and three copies respectively (Section~\ref{sec:example}); with binary weights either step can require $p$ copies. 
\subsection{Results}
We use the exact subgroup-state oracle model of \cite{ImranIvanyos24}. Section~\ref{sec:prelim} describes the group operations and source conversions.

\begin{theorem}\label{thm:all}
Fix $c\ge1$. Let $G$ be a nilpotent group of class at most $c$, given by generators and black-box group operations with unique $\ell$-bit encodings. Suppose the prime divisors of $|G|$ are supplied and the Fourier transform modulo each such prime and its inverse have exact polynomial-size implementations in the uniform circuit model of Section~\ref{sec:prelim}. Let $U_H$ prepare from zero a fixed purification of the subgroup state $\Gamma_{G,H}$ (Section~\ref{sec:states}). Given access to $U_H$ and $U_H^{-1}$, an exact quantum algorithm outputs generators of $H$ using $\poly(\ell)$ elementary operations and $\poly(\log |G|)$ calls to these two oracles in total.
\end{theorem}

Theorem~\ref{thm:all} removes the bounded-prime hypothesis in \cite[Theorem~1]{ImranIvanyos24}. For $p\le c$ we use the zero-sum method of that paper. For $p>c$ the new conversion works on the Sylow $p$-subgroup with an arity bounded uniformly in $p$ for fixed class and layer rank. A simpler descent suffices when the exponents of the large-prime Sylow subgroups satisfy the following condition.

\begin{theorem}\label{thm:main}
Fix integers $c,e\ge1$. Under the hypotheses of Theorem~\ref{thm:all}, suppose that for each prime $p>c$ dividing $|G|$ the Sylow $p$-subgroup has exponent dividing $p^e$. An exact quantum algorithm recovers $H$ using $\poly(\ell)$ elementary operations and $\poly(\log|G|)$ applications of the source oracle and its inverse. For each $p>c$, the algorithm uses at most $c$ calls to the procedure for the image modulo the commutator and dispenses with normalizer computations.
\end{theorem}

The dependence on $e$ in Theorem~\ref{thm:main} enters only through the number of layers of the central series used. Theorem~\ref{thm:all} removes it by a reduction to semi-elementary sections, for which we give a self-contained proof in Sections~\ref{sec:normalizer} and~\ref{sec:reduction}.

The reduction to semi-elementary sections follows \cite[Proposition~1]{ImranIvanyos24}, which invoked the normalizer method of Kantor and Luks \cite{KantorLuks90} for bounded primes. Earlier work also describes normalizers for $p$-groups in refined polycyclic presentations \cite[Section~3]{ISS12}. Proposition~\ref{prop:normalizer} gives an explicit exact implementation for black-box $p$-groups at arbitrary supplied $p$. Remark~\ref{rem:omega} corrects the construction of the subgroup of elements of order dividing $p$ in an abelian quotient, which is needed in the earlier reduction, when the quotient is given by an arbitrary generating set.

Both results rely on the algorithm of Ivanyos and Santha for systems of diagonal equations, which we restate in the form we need in Section~\ref{sec:sde} (Proposition~\ref{prop:weights}).

\subsection{Organization}
Section~\ref{sec:prelim} collects the model, the facts about black-box groups we use, subgroup states, and polynomial sequences. Section~\ref{sec:cover} constructs $\cP(G)$, proves its properties and illustrates them on abelian groups, the Heisenberg group and $\mathrm{UT}_4(\Fp)$. Section~\ref{sec:hsmc} computes $HG'$ for $p$-groups with $p>c$: it proves the weighted conversion lemma, restates the Ivanyos--Santha algorithm in the form we need, and combines them. Section~\ref{sec:main} proves Theorem~\ref{thm:main}, works through the Heisenberg group in full, and gives the normalizer algorithm, the reduction to semi-elementary sections and the proof of Theorem~\ref{thm:all}. Section~\ref{sec:remarks} contains concluding remarks and open problems.

\section{Preliminaries}\label{sec:prelim}

\subsection{Notation and group theory}
For elements $x,y$ of a group, $[x,y]=x^{-1}y^{-1}xy$, $x^y=y^{-1}xy$, and $[x_1,\dots,x_k]=[[x_1,\dots,x_{k-1}],x_k]$. For subgroups $K,L$ we write $[K,L]=\langle[x,y]:x\in K,\ y\in L\rangle$, $K'=[K,K]$, $K^p=\langle x^p:x\in K\rangle$, $N_K(L)$ for the normalizer of $L$ in $K$, and $\exp(K)$ for the exponent of a finite group $K$. The lower central series is $\gamma_1(G)=G$, $\gamma_{k+1}(G)=[\gamma_k(G),G]$, and $G$ has class at most $c$ if $\gamma_{c+1}(G)=1$. We write $A_k=\gamma_k(G)/\gamma_{k+1}(G)$; this is an abelian group, written additively. For a finite $p$-group $K$, $\Phi(K)=K'K^p$ is the Frattini subgroup, and for an abelian $p$-group $A$, $\Omega_1(A)$ is its subgroup of elements of order dividing $p$. We use the following standard facts from group theory \cite{Robinson}:
\begin{enumerate}[label=(G\arabic*),leftmargin=2.8em]
\item\label{G:filtration} $[\gamma_i(G),\gamma_j(G)]\le\gamma_{i+j}(G)$.
\item\label{G:tensor} The map $(x_1,\dots,x_k)\mapsto[x_1,\dots,x_k]\gamma_{k+1}(G)$ is well defined and multilinear on $(G/G')^k$, and its values generate $A_k$. It therefore induces a surjective homomorphism $(G/G')^{\otimes_{\Z} k}\twoheadrightarrow A_k$. In particular, if $G/G'$ is elementary abelian, so is every $A_k$.
\item\label{G:frattini} Let $K$ be a finite nilpotent group and $H\le K$. If $HK'=K$, then $H=K$. If $H<K$, then $H<N_K(H)$.
\end{enumerate}
A $p$-group $S$ is \emph{semi-elementary} if $S/S'$ is elementary abelian.

For a prime $p$, $v_p$ is the $p$-adic valuation. For $n\in\Z$ and $i\ge0$, $\binom ni=n(n-1)\cdots(n-i+1)/i!$, with $\binom n0=1$; it is an integer. The falling factorial $i!\binom ni=n(n-1)\cdots(n-i+1)$ is a monic polynomial in $n$ of degree $i$ with integer coefficients, and with $\genfrac\{\}{0pt}{}{r}{i}$ the Stirling numbers of the second kind,
\begin{equation}\label{eq:stirling}
n^r=\sum_{i=0}^{r}\genfrac\{\}{0pt}{}{r}{i}\,i!\binom ni .
\end{equation}
The finite field with $p$ elements is $\Fp$, $\omega=e^{2\pi\mathrm{i}/p}$, and $\mathbf e_j$ denotes the $j$-th standard unit vector.

\subsection{Model of computation and black-box groups}
We use the uniform circuit model of Nishimura and Ozawa \cite{NO05}, extended as in \cite[Section~2.1]{ImranIvanyos24} by exact polynomial-size implementations of the Fourier transform $\mathrm{QFT}_p$ over $\Z/p\Z$ and its inverse, for each supplied prime $p$ dividing $|G|$. For bounded primes a fixed finite gate set suffices. The exact abelian algorithm over $(\Z/p^a\Z)^n$ uses only transforms modulo $p$ \cite[Theorem~1]{ImranIvanyos22}. For a squarefree product $m=\prod_i p_i$ of supplied primes, as used in \cite[Theorem~2]{ImranIvanyos22} to compute Sylow subgroups, $\mathrm{QFT}_m$ factors by the Chinese remainder theorem into the transforms $\mathrm{QFT}_{p_i}$ via reversible coordinate maps. To prepare a uniform exponent modulo $p^a$, we prepare $a$ uniform base-$p$ digits with $\mathrm{QFT}_p$ and reversibly encode their value. All arithmetic on superposed group elements is performed reversibly, with temporary registers uncomputed after use; workspace that is not uncomputed becomes part of the purifying register, as in the conversion of Section~\ref{sec:conversion}. In the standard bounded-error model over a fixed finite gate set, replacing the exact Fourier transforms and exact group subroutines by their standard approximate counterparts gives a bounded-error polynomial-time algorithm.

A black-box group with unique encoding \cite{BabaiSzemeredi84} has its elements encoded by binary strings of length $\ell$, and multiplication and inversion are given by oracles; in particular $|G|\le2^\ell$. For a nilpotent black-box group $G$ whose order has known prime divisors, the following procedures are exact and run in time polynomial in $\ell$ and the number of given generators \cite{ImranIvanyos22,ImranIvanyos24}.
\begin{enumerate}[label=(F\arabic*),leftmargin=2.8em]
\item\label{F:membership} Orders of groups and elements, and membership in subgroups given by generators.
\item\label{F:series} Sylow subgroups, commutator subgroups $[K,L]$ of subgroups given by generators, and the lower central series \cite[Section~2.2]{ImranIvanyos24}.
\item\label{F:quotient} For a subgroup $L\le K$, a canonical representative $\mathrm{rep}_L(x)$ of each left coset $xL$, together with $\mathrm{rep}_L(x)^{-1}x\in L$; for normal $L$, an encoding of $K/L$ as a black-box group with unique encoding \cite[Section~2.2]{ImranIvanyos24}.
\item\label{F:abelian} For a normal subgroup $M$ of a subgroup $K$ with $K/M$ abelian, elements $x_1,\dots,x_t\in K$ such that $K/M$ is the direct sum of the cyclic groups generated by the $x_iM$, together with their orders and the coordinates of any element of $K/M$ in this decomposition. This is the exact abelian hidden subgroup algorithm of \cite{ImranIvanyos22}, applied to the encoding of $K/M$ from \ref{F:quotient}.
\item\label{F:superposition} The uniform superposition over a subgroup given by generators, prepared exactly by the exact version of Watrous's method \cite{Watrous01} in \cite[Theorem~2]{ImranIvanyos22}.
\end{enumerate}
Since each procedure in \ref{F:membership}--\ref{F:abelian} is exact and returns a unique classical output, it can be applied coherently on superposed inputs, as needed for $\mathrm{rep}_L$ in restriction and pushing below, by copying the output and uncomputing the workspace with the inverse circuit.

Normal closures are computed by the usual closure procedure: to obtain the normal closure of a set $X\subseteq\langle \mathcal S\rangle$ in $\langle \mathcal S\rangle$, add conjugates $x^s$ $(x\in X,\ s\in \mathcal S)$ that are not yet in $\langle X\rangle$, as long as there are any. Each addition at least doubles $|\langle X\rangle|$, so the procedure stops after at most $\log_2|G|$ additions, each checked with \ref{F:membership}. At the end $\langle X\rangle$ is closed under conjugation by the generators, hence normal in the finite group $\langle \mathcal S\rangle$.

Every subgroup is stored by a generating set of size at most $\log_2|G|\le\ell$. A list of elements is \emph{pruned} by keeping an element only if it does not lie in the subgroup generated by the elements kept before it, which is tested by \ref{F:membership}. The pruned list generates the same subgroup, and each kept element at least doubles the order of the subgroup generated so far, so at most $\log_2|G|$ elements are kept. We prune after every step that produces a list of generators, such as the commutator subgroups $[K,L]$ in \ref{F:series}, products of subgroups such as $H_0Z_i$ and $K'H_0$, and the outputs of \textsc{HSMC}. Hence generating sets do not grow over the at most $(\log_p|G|)^2$ rounds of Algorithm~\ref{alg:reduce}, and every procedure above is called on inputs of size polynomial in $\ell$.

\subsection{Subgroup states and sources} \label{sec:states}
For $H\le G$ the subgroup state is the uniform mixture of the coset states,
\[
\Gam_{G,H}=\frac{1}{|G:H|}\sum_{aH\in G/H}\ket{aH}\bra{aH},\qquad \ket{aH}=|H|^{-1/2}\sum_{h\in H}\ket{ah}.
\]
The hidden subgroup is given by a \emph{source oracle}: a unitary $U_H$ that maps $\ket0$ to a fixed purification of $\Gam_{G,H}$, together with its inverse $U_H^{-1}$. If $f$ is a hiding function, then $|G|^{-1/2}\sum_x\ket x\ket{f(x)}$ is such a purification. We use the following characterization of purifications.

\begin{lemma}[{\cite[Lemma~1]{ImranIvanyos24}}]\label{lem:purification}
Let $V$ be a finite-dimensional Hilbert space. A state $\ket\psi\in\mathbb{C}G\otimes V$ is a purification of $\Gam_{G,H}$ if and only if $\ket\psi=|G|^{-1/2}\sum_{x\in G}\ket x\ket{v(x)}$ with unit vectors $\ket{v(x)}$ such that $\ket{v(x)}=\ket{v(x')}$ when $x^{-1}x'\in H$ and $\braket{v(x)}{v(x')}=0$ otherwise.
\end{lemma}

A \emph{source} for $(G,H)$ is a purification of $\Gam_{G,H}$, written as in Lemma~\ref{lem:purification}. A \emph{conversion} is a procedure that turns sources for one pair into sources for another. All conversions below are unitary, so they can be undone, as the exact abelian algorithm of \cite{ImranIvanyos22} requires. Two conversions are taken from \cite[Section~2.4]{ImranIvanyos24}: \emph{restriction} turns a source for $(G,H)$ into a source for $(K,H\cap K)$ when $K\le G$, and \emph{pushing} turns a source for $(G,H)$ into a source for $(G/L,H/L)$ when $L\le H$ is normal in $G$. Both use \ref{F:quotient}, and each turns one source into one source without oracle calls. We also need the following generalization of pushing, which we apply to the evaluation map $\varepsilon_1\colon\cP(G)\to G$ in Section~\ref{sec:cover}.

\begin{lemma}[Pushing along a homomorphism]\label{lem:push}
Let $\pi\colon Q\to G$ be a surjective homomorphism, let $R\le Q$ with $\ker\pi\le R$, and let $\sigma\colon G\to Q$ be a map with $\pi\circ\sigma=\mathrm{id}$ such that $u\mapsto(\pi(u),\sigma(\pi(u))^{-1}u)$ can be computed reversibly. Then a source for $(Q,R)$ can be converted exactly and unitarily into a source for $(G,\pi(R))$, without oracle calls.
\end{lemma}

\begin{proof}
Write the source as $|Q|^{-1/2}\sum_u\ket u\ket{v(u)}$ and replace $\ket u$ by $\ket{\pi(u)}\ket{k}$ with $k=\sigma(\pi(u))^{-1}u\in\ker\pi$. The state becomes
\[
|G|^{-1/2}\sum_{g\in G}\ket g\ket{v'(g)},\qquad \ket{v'(g)}=|\ker\pi|^{-1/2}\sum_{k\in\ker\pi}\ket k\ket{v(\sigma(g)k)}.
\]
Let $g'=gx$. If $x\in\pi(R)$, then $\sigma(g)^{-1}\sigma(g')\in\pi^{-1}(x)\subseteq R$, because $\ker\pi\le R$; write $\sigma(g')=\sigma(g)\rho$ with $\rho\in R$. Then $\sigma(g')k=\sigma(g)k\cdot k^{-1}\rho k$ and $k^{-1}\rho k\in R$, so $\ket{v(\sigma(g')k)}=\ket{v(\sigma(g)k)}$ and $\ket{v'(g')}=\ket{v'(g)}$. If $x\notin\pi(R)$, then $(\sigma(g)k)^{-1}\sigma(g')k'\notin R$ for all $k,k'\in\ker\pi$, since its image under $\pi$ is $x$; hence $\braket{v'(g)}{v'(g')}=0$. The vectors $\ket{v'(g)}$ are unit vectors, and Lemma~\ref{lem:purification} applies.
\end{proof}

Ordinary pushing is the case $Q=G$, with $\pi$ the quotient map onto $G/L$ and $\sigma$ the representative map of \ref{F:quotient}.

\subsection{Polynomial sequences}
Let $G$ be a group. For a map $u\colon\Z\to G$ and $t\in\Z$ let $\partial_tu(n)=u(n+t)u(n)^{-1}$. A map $u\colon\Z\to G$ is a \emph{polynomial sequence} (with respect to the lower central series) if $\partial_{t_1}\cdots\partial_{t_i}u$ takes its values in $\gamma_i(G)$ for all $i\ge1$ and all $t_1,\dots,t_i\in\Z$. For example, $n\mapsto g^n$ is a polynomial sequence for every $g\in G$, since $\partial_tg^n=g^t$ is constant. We use the following classical results, stated in \cite{GreenTao12} for an arbitrary filtration, of which the lower central series is a special case.

\begin{theorem}[Lazard, Leibman; see {\cite{Lazard54,Leibman02}} and {\cite[Proposition~6.2]{GreenTao12}}]\label{thm:LL}
The polynomial sequences form a group under pointwise multiplication.
\end{theorem}

\begin{lemma}[Taylor expansion; cf.~{\cite[Lemma~6.7]{GreenTao12}}]\label{lem:taylor}
If $\gamma_{c+1}(G)=1$, then a map $u\colon\Z\to G$ is a polynomial sequence if and only if
\[
u(n)=g_0\,g_1^{\binom n1}g_2^{\binom n2}\cdots g_c^{\binom nc}\qquad(n\in\Z)
\]
for some $g_0\in G$ and $g_i\in\gamma_i(G)$ $(1\le i\le c)$, and the elements $g_i$ are then unique.
\end{lemma}

The result is stated in \cite{GreenTao12} in the setting of nilpotent Lie groups. We include a direct proof for finite groups.

\begin{proof}
For $g\in\gamma_i(G)$ the map $\beta_{g,i}(n)=g^{\binom ni}$ is a polynomial sequence. Its values lie in the abelian group $\langle g\rangle$, so $\partial_{t_1}\cdots\partial_{t_j}\beta_{g,i}(n)=g^{P(n)}$, where $P$ is obtained from $\binom ni$ by taking the corresponding differences and is an integer-valued polynomial of degree at most $i-j$. This value lies in $\langle g\rangle\le\gamma_i(G)\le\gamma_j(G)$ for $j\le i$, and it is $1$ for $j>i$. Constant maps are polynomial sequences. By Theorem~\ref{thm:LL}, every map of the stated form is therefore a polynomial sequence.

For the converse we use the following property of the iterated differences $\partial_1^j$. For $j\ge1$, $\partial_1^jw(n)$ is a word in $w(n),\dots,w(n+j)$ in which $w(n)$ and $w(n+j)$ each occur exactly once, with $w(n+j)$ appearing with exponent $+1$. This holds for $j=1$, and it passes from $j$ to $j+1$ because $\partial_1^{j+1}w(n)=\partial_1^jw(n+1)\,\bigl(\partial_1^jw(n)\bigr)^{-1}$, where $w(n+j+1)$ occurs only in the first factor and $w(n)$ only in the second. Two consequences follow for a polynomial sequence $w$.
\begin{enumerate}[(a)]
\item If $w(0)=\dots=w(i-1)=1$, then $w(i)=\partial_1^iw(0)\in\gamma_i(G)$.
\item If $\gamma_{c+1}(G)=1$ and $w(0)=\dots=w(c)=1$, then $w=1$. Indeed $\partial_1^{c+1}w=1$, so if $c+1$ consecutive values of $w$ are trivial, the occurrence of $w(n+c+1)$ (respectively $w(n)$) shows that the next value to the right (respectively to the left) is trivial too.
\end{enumerate}
Let $u$ be a polynomial sequence and put $g_0=u(0)$ and $w_0=g_0^{-1}u$, a polynomial sequence with $w_0(0)=1$. For $i=1,\dots,c$, suppose $w_{i-1}$ is a polynomial sequence vanishing at $0,\dots,i-1$, with $u=g_0\beta_{g_1,1}\cdots\beta_{g_{i-1},i-1}w_{i-1}$. Put $g_i=w_{i-1}(i)$, which lies in $\gamma_i(G)$ by (a), and $w_i=\beta_{g_i,i}^{-1}w_{i-1}$. Then $w_i$ is a polynomial sequence, it vanishes at $0,\dots,i-1$ because $\binom ni=0$ there, and $w_i(i)=g_i^{-1}g_i=1$. Finally $w_c=1$ by (b), which gives the expansion. Uniqueness follows from \eqref{eq:recursion} below, which recovers $g_0,\dots,g_c$ from $u(0),\dots,u(c)$.
\end{proof}

The coefficients can be read off from the values at $0,1,\dots,c$: since $\binom ii=1$ and $\binom ij=0$ for $j>i$,
\begin{equation}\label{eq:recursion}
g_0=u(0),\qquad g_i=\Bigl(g_0\,g_1^{\binom i1}\cdots g_{i-1}^{\binom i{i-1}}\Bigr)^{-1}u(i)\qquad(1\le i\le c).
\end{equation}
In particular each $g_i$ is a group word in $u(0),\dots,u(i)$. This is the group-theoretic analogue of Newton's forward-difference interpolation.

\begin{lemma}[Dilation]\label{lem:dilation-poly}
If $u$ is a polynomial sequence and $\theta\in\Z$, then $n\mapsto u(\theta n)$ is a polynomial sequence.
\end{lemma}

\begin{proof}
Put $w(n)=u(\theta n)$. Then $\partial_tw(n)=u(\theta n+\theta t)u(\theta n)^{-1}=(\partial_{\theta t}u)(\theta n)$, and by induction $\partial_{t_1}\cdots\partial_{t_i}w(n)=(\partial_{\theta t_1}\cdots\partial_{\theta t_i}u)(\theta n)\in\gamma_i(G)$.
\end{proof}

\section{The group of polynomial sequences}\label{sec:cover}

Throughout this section $G$ is a finite $p$-group of class at most $c$, where $c<p$, and $N$ is a power of $p$ such that $x^N=1$ for every $x\in G$ (for instance $N=|G|$).

\subsection{Definition and basic properties}

\begin{definition}\label{def:cover}
For $g\in G$ and $i\ge1$ let $\beta_{g,i}(n)=g^{\binom ni}$, and let $\lambda_g=\beta_{g,1}$, so $\lambda_g(n)=g^n$. For $\mathbf g=(g_1,\dots,g_c)$ with $g_i\in\gamma_i(G)$ let
\[
u_{\mathbf g}(n)=g_1^{\binom n1}g_2^{\binom n2}\cdots g_c^{\binom nc}.
\]
The set of these maps is denoted $\cP(G)$, and $\mathbf g$ is the vector of \emph{Taylor coordinates} of $u_{\mathbf g}$. For $n\in\Z$ let $\varepsilon_n(u)=u(n)$. For $\theta\in\Z$ prime to $p$ let $\delta_\theta(u)(n)=u(\theta n)$. For a subgroup $H\le G$ let
\[
\Ht=\{u\in\cP(G):u(n)\in H\text{ for all }n\in\Z\}.
\]
\end{definition}

\begin{lemma}[Periodicity]\label{lem:period}
If $1\le i<p$ and $g\in G$, then $\beta_{g,i}(n+N)=\beta_{g,i}(n)$ for all $n$. Consequently every $u\in\cP(G)$ is $N$-periodic, and we regard it as a map $\Z/N\Z\to G$.
\end{lemma}

\begin{proof}
The integer $i!\bigl(\binom{n+N}i-\binom ni\bigr)$ is the value at $N$ of a polynomial in $N$ with integer coefficients and zero constant term, so it is divisible by $N$. Since $i<p$, $i!$ is prime to $N$, so $N$ divides $\binom{n+N}i-\binom ni$, and $g^N=1$.
\end{proof}

\begin{proposition}[Structure of $\cP(G)$]\label{prop:cover}
\leavevmode
\begin{enumerate}[label=(\roman*),leftmargin=2.2em]
\item $\cP(G)$ is a group under pointwise multiplication, and it is the group of polynomial sequences $u$ with $u(0)=1$. Its elements correspond bijectively to their Taylor coordinates, so $|\cP(G)|=\prod_{i=1}^c|\gamma_i(G)|$, and the Taylor coordinates of $u$ are computed from $u(1),\dots,u(c)$ by \eqref{eq:recursion}.
\item Each $\varepsilon_n$ is a homomorphism $\cP(G)\to G$, and $\varepsilon_1$ is surjective, since $\varepsilon_1(\lambda_g)=g$.
\item For $\theta$ prime to $p$, $\delta_\theta$ is an automorphism of $\cP(G)$; it depends only on $\theta$ modulo $N$, and $\delta_\theta\delta_{\theta'}=\delta_{\theta\theta'}$.
\item The map $u\mapsto(u(1),\dots,u(c))$ is an injective homomorphism $\cP(G)\to G^c$.
\end{enumerate}
\end{proposition}

\begin{proof}
(i) By Lemma~\ref{lem:taylor}, the polynomial sequences with $u(0)=1$ are exactly the maps $u_{\mathbf g}$, with unique coordinates. They form a group by Theorem~\ref{thm:LL}, since evaluation at $0$ is a homomorphism. (ii) is clear. (iii) By Lemma~\ref{lem:dilation-poly}, $\delta_\theta(u)$ is a polynomial sequence, and $\delta_\theta(u)(0)=1$, so $\delta_\theta$ maps $\cP(G)$ to itself; it is a homomorphism because multiplication is pointwise, and $\delta_\theta\delta_{\theta'}(u)(n)=u(\theta\theta'n)$. By Lemma~\ref{lem:period}, $\delta_\theta$ depends only on $\theta$ modulo $N$, and if $\theta\theta'\equiv1\pmod N$ then $\delta_{\theta'}$ is the inverse of $\delta_\theta$. (iv) follows from (i), since $u(0)=1$ and \eqref{eq:recursion} recovers the coordinates from $u(1),\dots,u(c)$.
\end{proof}

By (iv), $\cP(G)$ is the subgroup of $G^c$ formed by the vectors $(u(1),\dots,u(c))$. It contains the vectors $(g,g^2,\dots,g^c)$ of the maps $\lambda_g$, but also the vectors of the maps $\beta_{g,i}$ with $g\in\gamma_i(G)$, $i\ge2$. We work with Taylor coordinates rather than a generating set, which avoids any argument about which elements generate $\cP(G)$.

\begin{example}[Abelian groups]\label{ex:abelian}
If $G$ is abelian ($c=1$), then $\cP(G)=\{\lambda_g:g\in G\}$, $u\mapsto u(1)$ is an isomorphism $\cP(G)\cong G$, $\Ht=\{\lambda_h:h\in H\}$, and $\delta_\theta(\lambda_g)=\lambda_g^\theta$. Nothing is gained, and nothing needs to be gained: the abelian algorithm applies directly.
\end{example}

\begin{example}[The Heisenberg group]\label{ex:heis}
Let $p\ge3$ and let $G$ be the Heisenberg group over $\Fp$. We write its elements as triples $(a,b,z)$, corresponding to the upper unitriangular $3\times3$ matrices with entries $a,b$ on the superdiagonal and $z$ in the corner, so that
\[
(a,b,z)(a',b',z')=(a+a',\ b+b',\ z+z'+ab'),\qquad (a,b,z)^n=\bigl(na,\ nb,\ nz+\tbinom n2ab\bigr).
\]
Here $c=2$, $N=p$, and $G'=\gamma_2(G)=\{(0,0,z)\}$. With $g_1=(a,b,z)$ and $g_2=(0,0,w)$ we get
\[
u(n)=g_1^ng_2^{\binom n2}=\Bigl(na,\ nb,\ nz+\tbinom n2(ab+w)\Bigr),
\]
so $\cP(G)$ is identified with the set of quadruples $(a,b,z,w)\in\Fp^4$, and $|\cP(G)|=p^4=|G|\cdot|G'|$. Comparing values at $n=1,2$ and using \eqref{eq:recursion} gives the product
\[
(a,b,z,w)(a',b',z',w')=\bigl(a+a',\ b+b',\ z+z'+ab',\ w+w'+ab'-a'b\bigr),
\]
so the commutator of two elements of $\cP(G)$ is recorded in both $z$ and $w$. A short computation with $\binom{\theta n}2=\theta^2\binom n2+\frac{\theta(\theta-1)}2n$ gives the dilation
\[
\delta_\theta(a,b,z,w)=\Bigl(\theta a,\ \theta b,\ \theta z+\tfrac{\theta(\theta-1)}{2}(ab+w),\ \theta^2w\Bigr).
\]
\end{example}

\subsection{Homogenization and the depth filtration}
Two properties of $\cP(G)$ drive the algorithm. Every hidden subgroup $H\le G$ lifts to a subgroup $\Ht$ of $\cP(G)$ that is invariant under all dilations, and $\cP(G)$ has a central filtration on whose layers the dilations act by scalars $\theta^r$.

\begin{lemma}[Homogenization by interpolation]\label{lem:interp}
Let $H\le G$. Then
\[
\Ht=\{u\in\cP(G):u(1),\dots,u(c)\in H\}=\{u_{\mathbf g}:g_i\in H\cap\gamma_i(G)\ (1\le i\le c)\}.
\]
Moreover $\Ht$ is a subgroup of $\cP(G)$, $\delta_\theta(\Ht)=\Ht$ for all $\theta$ prime to $p$, $\lambda_h\in\Ht$ for $h\in H$, and $\varepsilon_1(\Ht)=H$.
\end{lemma}

\begin{proof}
If $u(1),\dots,u(c)\in H$, then by \eqref{eq:recursion} and $u(0)=1$ all Taylor coordinates lie in $H$, and then every value $u(n)=\prod_ig_i^{\binom ni}$ lies in $H$. The other inclusions are clear. $\Ht$ is the intersection of $\cP(G)$ with the subgroup of maps with values in $H$, hence a subgroup. The values of $\delta_\theta(u)$ are values of $u$, so $\delta_\theta(\Ht)\subseteq\Ht$, with equality since $\delta_\theta$ is invertible. Finally $\lambda_h(n)=h^n\in H$, and $\varepsilon_1(\lambda_h)=h$.
\end{proof}

For a set $X$ and an abelian group $A$, $\Fun(X,A)$ denotes the group of maps $X\to A$ under pointwise addition.

\begin{definition}[Depth filtration]\label{def:depth}
For $1\le k\le c+1$ let $D_k=\{u\in\cP(G):u(n)\in\gamma_k(G)\text{ for all }n\}$.
\end{definition}

\begin{lemma}[Depth filtration]\label{lem:depth}
\leavevmode
\begin{enumerate}[label=(\roman*),leftmargin=2.2em]
\item $D_1=\cP(G)$, $D_{c+1}=1$, each $D_k$ is a normal subgroup stable under all $\delta_\theta$, $[\cP(G),D_k]\le D_{k+1}$, and $D_k=\{u_{\mathbf g}:g_i\in\gamma_{\max(i,k)}(G)\}$.
\item The map $\varphi_k\colon D_k\to\Fun(\Z/N\Z,A_k)$ given by $\varphi_k(u)(n)=u(n)\gamma_{k+1}(G)$ is a homomorphism with kernel $D_{k+1}$. For $u=u_{\mathbf g}\in D_k$, $\varphi_k(u)(n)=\sum_{i=1}^k\binom ni\,\bar g_i$, where $\bar g_i$ is the image of $g_i$ in $A_k$.
\item Every element of $\varphi_k(D_k)$ can be written uniquely as $n\mapsto\sum_{r=1}^kn^rb_r$ with $b_r\in A_k$, and every such map lies in $\varphi_k(D_k)$. Thus $D_k/D_{k+1}\cong\bigoplus_{r=1}^kV_{k,r}$ with $V_{k,r}=\{n\mapsto n^rb:b\in A_k\}\cong A_k$.
\item For $\theta$ prime to $p$, $\varphi_k(\delta_\theta u)$ is obtained from $\varphi_k(u)$ by replacing each $b_r$ with $\theta^rb_r$.
\item For $b\in\gamma_k(G)$ and $1\le r\le k$, let $\mu_{b,r}=\prod_{i=1}^r\beta_{b,i}^{\,i!\genfrac\{\}{0pt}{}{r}{i}}$. Then $\mu_{b,r}\in D_k$, $\mu_{b,r}(n)=b^{n^r}$, $\varphi_k(\mu_{b,r})=(n\mapsto n^r\bar b)$, where $\bar b$ is the image of $b$ in $A_k$, and $\delta_\theta(\mu_{b,r})=\mu_{b,r}^{\theta^r}$ exactly.
\end{enumerate}
\end{lemma}

\begin{proof}
(i) Normality, $\delta$-stability and $[\cP(G),D_k]\le D_{k+1}$ hold because the conditions are on values, and $\gamma_k(G)$ is normal with $[G,\gamma_k(G)]=\gamma_{k+1}(G)$. The description by coordinates follows from \eqref{eq:recursion}: the coordinates are words in the values, and conversely.

(ii) Pointwise reduction modulo $\gamma_{k+1}(G)$ is a homomorphism because $A_k$ is abelian; its kernel is $D_{k+1}$. For $u=u_{\mathbf g}\in D_k$, the factors $g_i^{\binom ni}$ with $i\le k$ lie in $\gamma_k(G)$ and commute modulo $\gamma_{2k}(G)\le\gamma_{k+1}(G)$ by \ref{G:filtration}, and those with $i>k$ lie in $\gamma_{k+1}(G)$.

(iii) Since $k<p$, the numbers $i!$ $(i\le k)$ are invertible modulo $N$, and $A_k$ is a $\Z/N\Z$-module, so, since $i!\binom ni$ is monic of degree $i$ in $n$, the families $\bigl(n\mapsto\binom ni\bigr)_{i\le k}$ and $(n\mapsto n^r)_{r\le k}$ are related by a triangular matrix with unit diagonal entries $1/i!$. For uniqueness, if $\sum_{r=1}^kn^rb_r=0$ for $n=1,\dots,k$, then, since the Vandermonde matrix $(n^r)_{n,r=1}^k$ has determinant $k!\prod_{1\le i<j\le k}(j-i)$, a unit modulo $p$ and hence modulo $N$, all $b_r=0$. Every map $n\mapsto n^rb$ is attained by (v).

(iv) $\varphi_k(\delta_\theta u)(n)=\varphi_k(u)(\theta n)=\sum_r\theta^rn^rb_r$.

(v) The factors of $\mu_{b,r}$ are powers of $b$, so they commute, and $\mu_{b,r}(n)=b^{\sum_ii!\genfrac\{\}{0pt}{}{r}{i}\binom ni}=b^{n^r}$ by \eqref{eq:stirling}. Each factor lies in $\cP(G)$ because $b\in\gamma_k(G)\le\gamma_i(G)$ for $i\le r\le k$. Finally $\delta_\theta(\mu_{b,r})(n)=b^{(\theta n)^r}=\bigl(b^{n^r}\bigr)^{\theta^r}$.
\end{proof}

\begin{lemma}[The top quotient]\label{lem:bottom}
The map $\varepsilon_1$ induces an isomorphism $\cP(G)/D_2\cong G/G'$, and $\varepsilon_1^{-1}(HG')=\Ht D_2$ for every $H\le G$. Moreover $\ker\varepsilon_1\le D_2$, and $\sigma(g)=\lambda_g$, with Taylor coordinates $(g,1,\dots,1)$, is a section of $\varepsilon_1$ for which $u\mapsto\bigl(u(1),\lambda_{u(1)}^{-1}u\bigr)$ is reversibly computable, as required in Lemma~\ref{lem:push}.
\end{lemma}

\begin{proof}
For $u=u_{\mathbf g}$ we have $u(1)=g_1$, and $u\in D_2$ if and only if $g_1\in G'$, since $g_i\in\gamma_i(G)\le G'$ for $i\ge2$. Hence $\varepsilon_1^{-1}(G')=D_2$, which gives the isomorphism and $\ker\varepsilon_1\le D_2$. If $u(1)=hx$ with $h\in H$ and $x\in G'$, then $\lambda_h^{-1}u\in\varepsilon_1^{-1}(G')=D_2$, so $u\in\lambda_hD_2\subseteq\Ht D_2$; the reverse inclusion follows from $\varepsilon_1(\Ht)=H$.
\end{proof}

\begin{example}[Layers of the Heisenberg cover]\label{ex:heis-layers}
In Example~\ref{ex:heis}, $D_2=\{(0,0,z,w)\}\cong\Fp^2$ and $\varphi_2(u)(n)=nz+\binom n2w=n\bigl(z-\tfrac w2\bigr)+n^2\tfrac w2$. Thus $V_{2,1}$ and $V_{2,2}$ are given by the coordinates $b_1=z-\frac w2$ and $b_2=\frac w2$, and by the dilation formula of Example~\ref{ex:heis}, $\delta_\theta$ multiplies $b_1$ by $\theta$ and $b_2$ by $\theta^2$. The element $\mu_{(0,0,1),2}$ is the sequence $n\mapsto(0,0,n^2)$, that is, the quadruple $(0,0,1,2)$ since $n^2=n+2\binom n2$, and $\mu_{(0,0,1),1}=\lambda_{(0,0,1)}=(0,0,1,0)$.
\end{example}

\begin{example}[$\mathrm{UT}_4(\Fp)$]\label{ex:ut4}
Let $p\ge5$ and $G=\mathrm{UT}_4(\Fp)$, of class $3$. The terms $\gamma_1,\gamma_2,\gamma_3$ consist of the matrices supported on the superdiagonals of index $\ge1$, $\ge2$, $\ge3$, so $|A_1|=p^3$, $|A_2|=p^2$, $|A_3|=p$, and $|\cP(G)|=p^6\cdot p^3\cdot p=p^{10}$. The depth layers are $D_3\cong V_{3,1}\oplus V_{3,2}\oplus V_{3,3}\cong\Fp^3$ and $D_2/D_3\cong V_{2,1}\oplus V_{2,2}\cong\Fp^4$, and $\cP(G)/D_2\cong G/G'\cong\Fp^3$.
\end{example}

\subsection{Computing in \texorpdfstring{$\cP(G)$}{P(G)}}
We encode $u\in\cP(G)$ by its Taylor coordinates, each in the unique encoding of $G$; by Proposition~\ref{prop:cover}(i) this makes $\cP(G)$ a black-box group with unique encodings of length $c\ell$. Algorithm~\ref{alg:arith} gives the operations we need. Steps~2--6, and Step~1 when $t=c$ (in general $O(tc\log N)$), are exact classical computations with $O(c^2\log N)$ group operations of $G$, where $\log N\le\ell$ for $N=|G|$; they are carried out reversibly, with workspace uncomputed. In particular \textsc{Dilate} is reversible as a function of the pair $(\theta,\mathbf g)$, so it can be applied with $\theta$ in superposition. Step~7 is the only quantum subroutine.

\begin{algo}[Arithmetic in $\cP(G)$]\label{alg:arith}
Elements of $\cP(G)$ are given by their Taylor coordinates $\mathbf g=(g_1,\dots,g_c)$.
\begin{enumerate}[1.]
\item \textsc{Values}$(\mathbf g;n_1,\dots,n_t)$: return $\bigl(\prod_{i=1}^c g_i^{\binom{n_j}{i}\bmod N}\bigr)_{j=1}^t$, with the powers computed by repeated squaring. The residues $\binom{n_j}i\bmod N$ are well defined by Lemma~\ref{lem:period} and computable since $i!$ is a unit modulo $N$.
\item \textsc{Taylor}$(v_1,\dots,v_c)$, from the values at $1,\dots,c$ (and $v_0=1$): for $i=1,\dots,c$ put $g_i=\bigl(g_1^{\binom i1}\cdots g_{i-1}^{\binom i{i-1}}\bigr)^{-1}v_i$, as in \eqref{eq:recursion}, and return $(g_1,\dots,g_c)$.
\item \textsc{Mul}$(\mathbf g,\mathbf h)$: compute $(v_i)=\textsc{Values}(\mathbf g;1,\dots,c)$ and $(w_i)=\textsc{Values}(\mathbf h;1,\dots,c)$, and return $\textsc{Taylor}(v_1w_1,\dots,v_cw_c)$. This is correct because multiplication is pointwise and an element is determined by its values at $1,\dots,c$ (Proposition~\ref{prop:cover}(iv)).
\item \textsc{Inv}$(\mathbf g)$: return $\textsc{Taylor}(v_1^{-1},\dots,v_c^{-1})$, where $(v_i)=\textsc{Values}(\mathbf g;1,\dots,c)$.
\item \textsc{Dilate}$(\theta,\mathbf g)$: compute $(v_1,\dots,v_c)=\textsc{Values}(\mathbf g;\theta\cdot1\bmod N,\dots,\theta c\bmod N)$ and return $\textsc{Taylor}(v_1,\dots,v_c)$.
\item \textsc{Special elements}: $\lambda_g$ has Taylor coordinates $(g,1,\dots,1)$; $\beta_{g,i}$, for $g\in\gamma_i(G)$, has $g$ in position $i$ and $1$ elsewhere; and $\mu_{b,r}=\textsc{Taylor}\bigl(b^{1^r},b^{2^r},\dots,b^{c^r}\bigr)$ for $b\in\gamma_k(G)$, $r\le k$, by Lemma~\ref{lem:depth}(v).
\item \textsc{UniformSuperposition}: prepare uniform superpositions over $\gamma_1(G),\dots,\gamma_c(G)$ by \ref{F:series} and \ref{F:superposition}, and return their tensor product, which is uniform over $\cP(G)$ because Taylor coordinates are in bijection with $\cP(G)$.
\end{enumerate}
\end{algo}

\section{The hidden subgroup modulo the commutator subgroup}\label{sec:hsmc}

In this section $G$ is a black-box $p$-group of class at most $c<p$, given by generators, with a source oracle for $H\le G$, and we compute $HG'$. Section~\ref{sec:conversion} gives the conversion step, which transports sources through one central layer with weights $s_j^r$, Section~\ref{sec:sde} finds these weights, and Section~\ref{sec:hsmcalg} combines them along the depth filtration of $\cP(G)$.

\subsection{The weighted conversion}\label{sec:conversion}

Here $Q$ is a finite black-box group, $R\le Q$, and $M\le R$ is a normal subgroup of $Q$. Let $z_1,\dots,z_d\in Q$, put $Z=M\langle z_1,\dots,z_d\rangle$, and assume that $Z/M$ is a central elementary abelian $p$-subgroup of $Q/M$ of rank $d$ with basis $z_1M,\dots,z_dM$. For $\mathbf a\in\Fp^d$ let $z(\mathbf a)=z_1^{a_1}\cdots z_d^{a_d}$, with $a_j\in\{0,\dots,p-1\}$. Then $Z$ is normal in $Q$ and $RZ$ is a subgroup. In Section~\ref{sec:hsmcalg} the lemma is applied with $Q=\cP(G)$, the dilations $\delta_s$ of $\cP(G)$, $R=\Ht M$, and $M$ running through an increasing chain of normal subgroups from $1$ to $D_2$.

The conversion keeps the group $Q$ fixed and enlarges the hidden subgroup from $R$ to $RZ$. Since $M\le R$, right multiplication by $M$ does not change the sources, so $M$ is factored out implicitly and we never need to encode the quotient $Q/M$. In particular, all computations take place in $\cP(G)$, whose elements are encoded uniquely by their Taylor coordinates, and no canonical coset representatives or generators of $\cP(G)$ are needed.

\begin{lemma}[Weighted conversion]\label{lem:conversion}
In this setting, let $r\ge1$, and let $\delta_s$ $(s\in\Fp^\times)$ be automorphisms of $Q$ with $\delta_s(R)=R$, $\delta_s(M)=M$ and $\delta_s(z_j)\in z_j^{s^r}M$ for all $j$, such that $(s,x)\mapsto(s,\delta_s(x))$ can be computed reversibly. Assume a deterministic algorithm that, given $\mathbf y_1,\dots,\mathbf y_m\in\Fp^d$, returns $\mathbf s\in\Fp^m\setminus\{0\}$ with $\sum_{j=1}^ms_j^r\,\mathbf y_j=0$. Then $m$ sources for $(Q,R)$ can be converted exactly and unitarily into one source for $(Q,RZ)$ by Algorithm~\ref{alg:convert}, using one reversible solver call, $O(m)$ controlled dilation evaluations and their uncomputations, and $O(m(1+d\log p))$ further group operations. Step~1 uses $dm$ transforms over $\Fp$ for the character labels and another $dm$ to prepare the uniform coefficient registers. Preparation of the uniform state over $Q$ in Step~3 is additional.
\end{lemma}

\begin{algo}[Weighted conversion]\label{alg:convert}
\emph{Input:} $m$ sources $|Q|^{-1/2}\sum_{x_j\in Q}\ket{x_j}\ket{v_j(x_j)}$ for $(Q,R)$, elements $z_1,\dots,z_d$, the maps $\delta_s$, and a weight solver. \emph{Output:} a source for $(Q,RZ)$. We write $Y=(\mathbf y_1,\dots,\mathbf y_m)$ for a tuple of labels, and the Fourier transform over $\Fp^d$ is $\ket{\mathbf a}\mapsto p^{-d/2}\sum_{\mathbf y\in\Fp^d}\omega^{\mathbf y\cdot\mathbf a}\ket{\mathbf y}$.
\begin{enumerate}[1.]
\item For $j=1,\dots,m$, transform the $j$-th source as follows, writing $v=v_j$.
\begin{enumerate}[(a)]
\item Append $p^{-d/2}\sum_{\mathbf a\in\Fp^d}\ket{\mathbf a}$:
\[
|Q|^{-1/2}p^{-d/2}\sum_{x\in Q}\sum_{\mathbf a\in\Fp^d}\ket x\ket{\mathbf a}\ket{v(x)}.
\]
\item Apply $\ket x\ket{\mathbf a}\mapsto\ket{xz(\mathbf a)}\ket{\mathbf a}$ and reindex $x\mapsto xz(\mathbf a)^{-1}$:
\[
|Q|^{-1/2}p^{-d/2}\sum_{x\in Q}\sum_{\mathbf a\in\Fp^d}\ket x\ket{\mathbf a}\ket{v(xz(\mathbf a)^{-1})}.
\]
\item Apply the Fourier transform over $\Fp^d$ to $\ket{\mathbf a}$, and call the result the label register $\ket{\mathbf y_j}$:
\[
|Q|^{-1/2}\sum_{x\in Q}\sum_{\mathbf y\in\Fp^d}\ket x\ket{\mathbf y}\ket{w_{j,\mathbf y}(x)},\qquad
\ket{w_{j,\mathbf y}(x)}=p^{-d}\sum_{\mathbf a\in\Fp^d}\omega^{\mathbf y\cdot\mathbf a}\ket{v_j(xz(\mathbf a)^{-1})}.
\]
\end{enumerate}
With the label registers collected in front, the $m$ sources together are
\[
\sum_{Y}\ket{Y}\bigotimes_{j=1}^m\Bigl(|Q|^{-1/2}\sum_{x_j\in Q}\ket{x_j}\ket{w_{j,\mathbf y_j}(x_j)}\Bigr).
\]
\item Run the solver reversibly on the label registers to compute $\mathbf s=\mathbf s(Y)=\textsc{Solver}(Y)$ into a new register, keeping the workspace $\mathrm{work}(Y)$:
\[
\sum_{Y}\ket{Y}\ket{\mathbf s(Y),\mathrm{work}(Y)}\bigotimes_{j=1}^m\Bigl(|Q|^{-1/2}\sum_{x_j\in Q}\ket{x_j}\ket{w_{j,\mathbf y_j}(x_j)}\Bigr).
\]
No register is measured; $\mathbf s$ and the workspace are functions of $Y$.
\item Prepare a new register $|Q|^{-1/2}\sum_{x\in Q}\ket x$. For $Q=\cP(G)$ use \textsc{UniformSuperposition} (Algorithm~\ref{alg:arith}), which works with the Taylor coordinates and needs generators of the groups $\gamma_i(G)$; for a group $Q$ given by generators, \ref{F:superposition} applies.
\item For $j=1,\dots,m$ with $s_j\ne0$, controlled by the register holding $\mathbf s$, compute $\delta_{s_j}(x)^{-1}$ into a temporary register, apply $\ket{x_j}\mapsto\ket{x_j\,\delta_{s_j}(x)^{-1}}$ to the group register of the $j$-th source, and uncompute the temporary dilation and arithmetic registers. After reindexing $q=x_j\,\delta_{s_j}(x)^{-1}$, the state is
\[
|Q|^{-1/2}\sum_{x\in Q}\ket x\ket{\Xi(x)},\qquad
\ket{\Xi(x)}=\sum_{Y}\ket{Y}\ket{\mathbf s(Y),\mathrm{work}(Y)}\bigotimes_{j=1}^m\ket{\Psi_j^Y(x)},
\]
where
\[
\ket{\Psi_j^Y(x)}=
\begin{cases}
|Q|^{-1/2}\sum_{q\in Q}\ket q\ket{w_{j,\mathbf y_j}(q\,\delta_{s_j}(x))}, & s_j\ne0,\\[2pt]
|Q|^{-1/2}\sum_{q\in Q}\ket q\ket{w_{j,\mathbf y_j}(q)}, & s_j=0.
\end{cases}
\]
\item Return the register $\ket x$ as the group register; all other registers form the purifying system.
\end{enumerate}
\end{algo}

\begin{proof}
\emph{Labels.} Fix $j$ and write $v=v_j$ and $w_{\mathbf y}=w_{j,\mathbf y}$ for the vectors produced in Step~1(c) of Algorithm~\ref{alg:convert}. They have the following properties.
\begin{enumerate}[label=(\alph*),leftmargin=2em]
\item $\ket{w_{\mathbf y}(xz(\mathbf a_0)\eta)}=\omega^{\mathbf y\cdot\mathbf a_0}\ket{w_{\mathbf y}(x)}$ for $\mathbf a_0\in\Fp^d$ and $\eta\in M$. Indeed, since $Z/M$ is central and elementary abelian in $Q/M$ and $M$ is normal, $z(\mathbf a_0)\eta z(\mathbf a)^{-1}\in z(\mathbf a-\mathbf a_0)^{-1}M$, and right multiplication by elements of $M\le R$ does not change $v$; substitute $\mathbf a'=\mathbf a-\mathbf a_0$.
\item $\ket{w_{\mathbf y}(x\rho)}=\ket{w_{\mathbf y}(x)}$ for $\rho\in R$, because $x\rho z^{-1}=xz^{-1}\cdot z\rho z^{-1}$ and $z\rho z^{-1}\in\rho M\subseteq R$ for $z\in Z$.
\item If $x^{-1}x'\notin RZ$, then $\braket{w_{\mathbf y}(x)}{w_{\mathbf y'}(x')}=0$ for all $\mathbf y,\mathbf y'$, because $xz^{-1}$ and $x'z'^{-1}$ lie in the same left coset of $R$ only if $x^{-1}x'\in z^{-1}Rz'\subseteq RZ$.
\end{enumerate}

\emph{Cancellation.} Write $\ket{F_Y(x)}=\bigotimes_{j=1}^m\ket{\Psi_j^Y(x)}$ in the final state of Step~4, so that $\ket{\Xi(x)}=\sum_Y\ket Y\ket{\mathbf s(Y),\mathrm{work}(Y)}\ket{F_Y(x)}$. The registers $\ket{Y}\ket{\mathbf s(Y),\mathrm{work}(Y)}$ do not depend on $x$, and they are orthogonal for different $Y$. Hence it suffices to show, for each fixed $Y$, that $\ket{F_Y(x)}$ is constant on left cosets of $RZ$, that $\braket{F_Y(x)}{F_Y(x')}=0$ when $x^{-1}x'\notin RZ$, and that $\|F_Y(x)\|$ does not depend on $x$. Fix $Y$, and write $\mathbf s=\mathbf s(Y)$.

Let $\rho\in R$. For $s_j\ne0$, $\delta_{s_j}(x\rho)=\delta_{s_j}(x)\delta_{s_j}(\rho)$ with $\delta_{s_j}(\rho)\in R$, so $\ket{\Psi_j^Y(x\rho)}=\ket{\Psi_j^Y(x)}$ by (b), applied with argument $q\,\delta_{s_j}(x)$. For $s_j=0$ the factor does not depend on $x$. Hence $\ket{F_Y(x\rho)}=\ket{F_Y(x)}$.

Let $\zeta\in Z$, say $\zeta\in z(\mathbf a_0)M$. Since $\delta_s(M)=M$, $\delta_s(z_i)\in z_i^{s^r}M$ for all $i$, and $Z/M$ is central and elementary abelian, we have $\delta_s(\zeta)\in z(s^r\mathbf a_0)M$. For $s_j\ne0$, (a) applied with argument $q\,\delta_{s_j}(x)$ gives
\[
\ket{\Psi_j^Y(x\zeta)}=\omega^{s_j^r\,\mathbf y_j\cdot\mathbf a_0}\ket{\Psi_j^Y(x)},
\]
and for $s_j=0$ this holds trivially, with phase $\omega^0=1$. The product of these phases over $j$ is $\omega^{(\sum_js_j^r\mathbf y_j)\cdot\mathbf a_0}=1$, since $\sum_js_j^r\mathbf y_j=0$ by the choice of $\mathbf s$. Hence $\ket{F_Y(x\zeta)}=\ket{F_Y(x)}$. Every element of $RZ$ has the form $\rho\zeta$ with $\rho\in R$ and $\zeta\in Z$, so $\ket{F_Y(x\rho\zeta)}=\ket{F_Y(x\rho)}=\ket{F_Y(x)}$, and $\ket{F_Y}$ is constant on left cosets of $RZ$.

Let $x^{-1}x'\notin RZ$. Since $\mathbf s\ne0$, there is a $j$ with $s_j\ne0$. The automorphism $\delta_{s_j}$ satisfies $\delta_{s_j}(R)=R$, and $\delta_{s_j}(Z)=Z$, because $\delta_{s_j}(M)=M$, $\delta_{s_j}(z_i)\in z_i^{s_j^r}M\subseteq Z$ for all $i$, and $Z$ is finite. Hence $\delta_{s_j}(RZ)=RZ$, and for every $q\in Q$,
\[
\bigl(q\,\delta_{s_j}(x)\bigr)^{-1}q\,\delta_{s_j}(x')=\delta_{s_j}(x^{-1}x')\notin RZ.
\]
By (c), every term of
\[
\braket{\Psi_j^Y(x)}{\Psi_j^Y(x')}=|Q|^{-1}\sum_{q\in Q}\braket{w_{j,\mathbf y_j}(q\,\delta_{s_j}(x))}{w_{j,\mathbf y_j}(q\,\delta_{s_j}(x'))}
\]
vanishes, so $\braket{F_Y(x)}{F_Y(x')}=0$. As this holds for every $Y$, $\braket{\Xi(x)}{\Xi(x')}=0$.

Finally, reindexing $q\mapsto q\,\delta_{s_j}(x)^{-1}$ gives
\[
\|\Psi_j^Y(x)\|^2=|Q|^{-1}\sum_{q\in Q}\|w_{j,\mathbf y_j}(q)\|^2,
\]
which does not depend on $x$. Hence $\|\Xi(x)\|^2=\sum_Y\prod_j\|\Psi_j^Y(x)\|^2$ does not depend on $x$. It equals $1$ because the procedure is unitary and the final state has norm $1$. By Lemma~\ref{lem:purification}, the state is a source for $(Q,RZ)$.
\end{proof}
\begin{remark}[Binary weights]
If $p-1\mid r$, then $s^r=1$ for all $s\in\Fp^\times$, the condition $\sum_js_j^r\mathbf y_j=0$ asks for a zero-sum subsequence, and the lemma specializes to the conversion of \cite[Lemma~2]{ImranIvanyos24}. No transversality condition such as $R\cap Z=M$ is needed, and no label is ever measured.
\end{remark}

\begin{example}[Labels and weights]\label{ex:labels}
Let $p=5$, $d=1$, $r=2$, and suppose the three labels are $y_1=y_2=y_3=1$. Binary weights need a zero-sum subsequence of $(1,1,1)$, which does not exist; five copies of the label $1$ would be needed. With weights $s_j^2$ the vector $\mathbf s=(1,2,0)$ works, since $1^2+2^2=5\equiv0$: the first copy is multiplied by $x^{-1}$, the second by $\delta_2(x)^{-1}$, and the third is left unused.
\end{example}

\subsection{Solving the weight equations}\label{sec:sde}

The weight equation $\sum_js_j^r\mathbf y_j=0$ is a system of $d$ diagonal equations of degree $r$ in $m$ variables: writing $\mathbf y_j=(y_{1j},\dots,y_{dj})$, it reads
\begin{equation}\label{eq:sde}
\sum_{j=1}^my_{ij}\,s_j^r=0\qquad(i=1,\dots,d).
\end{equation}
Ivanyos and Santha \cite{IS17} studied the following problem, which we state with $m$ variables and $d$ equations; in \cite[Definition~1]{IS17} these numbers are called $n$ and $m$.

\begin{definition}[{\cite[Definition~1]{IS17}}]
For a finite field $\F_q$ and positive integers $m,d,\kappa$, the problem $\SDE(\F_q,m,d,\kappa)$ asks, given $y_{ij}\in\F_q$ $(1\le i\le d,\ 1\le j\le m)$, for a nonzero $(s_1,\dots,s_m)\in\F_q^m$ with $\sum_jy_{ij}s_j^\kappa=0$ for $i=1,\dots,d$.
\end{definition}

If $m>d\kappa$, a nonzero solution exists by the Chevalley--Warning theorem \cite[Chapter~6]{LidlNiederreiter}; the difficulty is to find one. For $\kappa=q-1$ the problem asks for a zero-sum subset of the columns.

\begin{fact}[{van de Woestijne \cite{vdW05}; see \cite[Fact~2]{IS17}}]\label{fact:vdW}
Given nonzero $a_1,\dots,a_{\kappa+1}\in\F_q$, a nonzero solution of $a_1x_1^\kappa+\dots+a_{\kappa+1}x_{\kappa+1}^\kappa=0$ can be found deterministically in time polynomial in $\kappa$ and $\log q$.
\end{fact}

\begin{theorem}[{\cite[Theorem~11 and the proof of Theorem~3]{IS17}}]\label{thm:IS}
Fix $\kappa\ge2$ dividing $q-1$. Put $B_\kappa(d)=\kappa^{\kappa(\kappa-1)/2}(d+1)^\kappa$ and $L_\kappa=\lceil\log_2(\kappa+1)\rceil$. If $m\ge B_\kappa(d)^{L_\kappa}$, then $\SDE(\F_q,m,d,\kappa)$ can be solved deterministically in time polynomial in $m$ and $\log q$.
\end{theorem}
\begin{remark}[How the threshold arises]\label{rem:threshold}
By \cite[Theorem~11]{IS17}, each block of $B_\kappa(d)$ vectors yields two disjoint representations of the same vector with explicit $\kappa$-th power coefficients. If their value is zero, a nonempty representation solves the system. Otherwise both representations are nonempty. Iterating on disjoint blocks as in the proof of \cite[Theorem~3]{IS17} gives $2^{L_\kappa}\ge\kappa+1$ disjoint representations of one vector, or a nontrivial zero representation at an earlier stage. Select $\kappa+1$ of the final representations and use Fact~\ref{fact:vdW} to find $(x_1,\dots,x_{\kappa+1})\ne0$ with $\sum_i x_i^\kappa=0$. Scaling the $i$-th representation by $x_i^\kappa$ and adding gives zero, and disjoint supports keep the resulting coefficient vector nonzero. We cite the proof rather than the statement of \cite[Theorem~3]{IS17} because the printed bound there omits the ceiling in $L_\kappa=\lceil\log_2(\kappa+1)\rceil$.
\end{remark}

We use the following sufficient numbers of labels:
\[
 W_\kappa(0)=1,\qquad W_1(d)=d+1,\qquad W_\kappa(1)=\kappa+1,
 \qquad W_\kappa(d)=B_\kappa(d)^{L_\kappa}\quad(\kappa,d\ge2).
\]
Rank-zero layers are skipped. Extend $L_\kappa=\lceil\log_2(\kappa+1)\rceil$ to $\kappa=1$, and put
\[
 a(\kappa)=\kappa L_\kappa,\qquad C_\kappa=\kappa^{\kappa(\kappa-1)L_\kappa/2},
\]
so that $a(1)=1$ and $C_1=1$. Then in every case
\begin{equation}\label{eq:Wbound}
 W_\kappa(d)\le C_\kappa(d+1)^{a(\kappa)}.
\end{equation}

\begin{lemma}[Reducing the degree; cf.~{\cite[Section~3]{IS17}}]\label{lem:degree}
Let $r\ge1$ and $\kappa=\gcd(r,p-1)$. From a nonzero solution $\mathbf x$ of $\sum_jx_j^\kappa\mathbf y_j=0$ one computes, with $O(m\log p)$ field operations, a nonzero solution $\mathbf s$ of $\sum_js_j^r\mathbf y_j=0$ with the same support.
\end{lemma}

\begin{proof}
Choose integers $0\le t<p-1$ and $t'$ with $tr+t'(p-1)=\kappa$, and put $s_j=x_j^t$, with $s_j=0$ if $x_j=0$. For $x_j\ne0$, $s_j^r=x_j^{tr}=x_j^{\kappa-t'(p-1)}=x_j^\kappa$.
\end{proof}

\begin{lemma}[Rank one]\label{lem:rank-one}
For $d=1$ and any $\kappa\ge1$, from $m\ge\kappa+1$ labels $y_1,\dots,y_m\in\Fp$ a nonzero $\mathbf x$ with $\sum_jx_j^\kappa y_j=0$ is found deterministically using $\poly(\kappa,\log p)$ operations on the first $\kappa+1$ labels, plus $O(m)$ time to write the output.
\end{lemma}

\begin{proof}
If some $y_j=0$ among the first $\kappa+1$ labels, take $\mathbf x=\mathbf e_j$. Otherwise apply Fact~\ref{fact:vdW} to $y_1,\dots,y_{\kappa+1}$ and set the remaining $x_j=0$.
\end{proof}

The following is the form in which we use these results.

\begin{proposition}[Weight solver]\label{prop:weights}
Fix $r\ge1$. There is a deterministic algorithm that, given a prime $p$, an integer $d\ge0$ and labels $\mathbf y_1,\dots,\mathbf y_m\in\Fp^d$ with $m\ge W_\kappa(d)$, where $\kappa=\gcd(r,p-1)$, returns $\mathbf s\in\Fp^m\setminus\{0\}$ with $\sum_js_j^r\mathbf y_j=0$, in time polynomial in $m$ and $\log p$. Since $\kappa\le r$, the number $\max_{\kappa\le r}W_\kappa(d)\le\max_{\kappa\le r}C_\kappa\,(d+1)^{a(r)}$ of labels always suffices; it is polynomial in $d$ and independent of $p$.
\end{proposition}

\begin{proof}
If $d=0$, return $\mathbf e_1$. Otherwise let $\kappa=\gcd(r,p-1)$, which divides $p-1$. View \eqref{eq:sde} with $r$ replaced by $\kappa$ as an instance of $\SDE(\Fp,m,d,\kappa)$. If $\kappa=1$, Gaussian elimination finds a nonzero solution since $m>d$. For $\kappa>1$ and $d=1$, use Lemma~\ref{lem:rank-one}. When $\kappa,d\ge2$, Theorem~\ref{thm:IS} gives a nonzero solution on the first $W_\kappa(d)$ labels, extended by zeros to length $m$. Lemma~\ref{lem:degree} turns $\mathbf x$ into the required $\mathbf s$. The algorithm returns the vector $\mathbf s$ itself and not only the powers $s_j^r$, as required by Lemma~\ref{lem:conversion}, which applies $\delta_{s_j}$.
\end{proof}

\begin{remark}[The case $p=c+1$]
In our application $r\le c<p$. If $p>c+1$, then $\kappa\le r<p-1$. If $p=c+1$ and $r=c$, then $\kappa=p-1$ and the weights reduce to $\{0,1\}$, the zero-sum case; since then $p=c+1$ is bounded, Proposition~\ref{prop:weights}, or the zero-sum algorithm of \cite[Theorem~2]{ImranIvanyos24}, applies.
\end{remark}

\subsection{Lifting and computing \texorpdfstring{$HG'$}{HG'}}\label{sec:hsmcalg}

Let $N=|G|$, compute $\gamma_k(G)$ by \ref{F:series}, and for $2\le k\le c$ compute by \ref{F:abelian} the structure of $A_k=\gamma_k(G)/\gamma_{k+1}(G)$. Let $p^{e_k}$ be the exponent of $A_k$. For $0\le t<e_k$ fix elements $b_{k,t,1},\dots,b_{k,t,d_{k,t}}\in\gamma_k(G)$ whose images form a basis of the elementary abelian group $p^tA_k/p^{t+1}A_k$.

\begin{lemma}[Lift]\label{lem:lift}
From $c$ sources for $(G,H)$, Algorithm~\ref{alg:lift} produces exactly and unitarily a source for $(\cP(G),\Ht)$, without further oracle calls.
\end{lemma}

\begin{algo}[Lift]\label{alg:lift}
\emph{Input:} $c$ sources $|G|^{-1/2}\sum_y\ket y\ket{v_i(y)}$ for $(G,H)$, $1\le i\le c$. \emph{Output:} a source for $(\cP(G),\Ht)$.
\begin{enumerate}[1.]
\item Prepare $\ket u$, uniform over $\cP(G)$, by \textsc{UniformSuperposition} (Algorithm~\ref{alg:arith}).
\item Compute $(u(1),\dots,u(c))=\textsc{Values}(u;1,\dots,c)$ into a workspace.
\item For $i=1,\dots,c$, apply $\ket y\mapsto\ket{y\,u(i)^{-1}}$ to the group register of the $i$-th source.
\item Uncompute the workspace and return $\ket u$ as the group register.
\end{enumerate}
\end{algo}

\begin{proof}
The state is $|\cP(G)|^{-1/2}\sum_u\ket u\ket{\Xi(u)}$ with
\[
\ket{\Xi(u)}=\bigotimes_{i=1}^c\Bigl(|G|^{-1/2}\sum_{y\in G}\ket y\ket{v_i(y\,u(i))}\Bigr).
\]
If $u^{-1}u'\in\Ht$, then $u'(i)\in u(i)H$ for all $i$, so $\ket{\Xi(u')}=\ket{\Xi(u)}$. If $u^{-1}u'\notin\Ht$, then by Lemma~\ref{lem:interp} there is an $i\le c$ with $u(i)^{-1}u'(i)\notin H$, and then $\ket{v_i(yu(i))}\perp\ket{v_i(yu'(i))}$ for every $y$, so the $i$-th factors are orthogonal. Lemma~\ref{lem:purification} applies.
\end{proof}

If $H$ is given by a hiding function $f$, the same procedure with $f(u(1)),\dots,f(u(c))$ computed into label registers gives a source with $c$ queries; this is the oracle that hides $\Ht$.

In Algorithm~\ref{alg:hsmc}, the subgroups $M$ and $R$ are not computed. They record the current hidden subgroup and the part of it that is factored out implicitly, as explained before Lemma~\ref{lem:conversion}; only the elements $z_j$ are computed.

\begin{algo}[\textsc{HSMC}: $HG'$ for a $p$-group of class at most $c<p$]\label{alg:hsmc}
\emph{Input:} a black-box $p$-group $G$ and a source oracle for $H$. \emph{Output:} generators of $HG'$.
\begin{enumerate}[1.]
\item Compute the $\gamma_k(G)$, the groups $A_k$ and the elements $b_{k,t,j}$ by \ref{F:series} and \ref{F:abelian}.
\item Put $M=1$ and $R=\Ht$. Sources for $(\cP(G),\Ht)$ come from Algorithm~\ref{alg:lift}.
\item For $k=c,c-1,\dots,2$, for $r=1,\dots,k$ (in any order), and for $t=e_k-1,\dots,0$, skip rank-zero pieces and otherwise proceed as follows:
\begin{enumerate}[(a)]
\item put $z_j=\mu_{b_{k,t,j},r}$ for $1\le j\le d_{k,t}$ (Lemma~\ref{lem:depth}(v)) and $Z=M\langle z_1,\dots,z_{d_{k,t}}\rangle$;
\item convert sources for $(\cP(G),R)$ into sources for $(\cP(G),RZ)$ by Algorithm~\ref{alg:convert}, with the maps $\delta_s$, $s\in\{1,\dots,p-1\}$, and the solver of Proposition~\ref{prop:weights} for the exponent $r$;
\item put $M=Z$ and $R=RZ$.
\end{enumerate}
\item Now $M=D_2$ and $R=\Ht D_2$. Push along $\varepsilon_1$ to sources for $(G,HG')$ (Lemmas~\ref{lem:push} and~\ref{lem:bottom}).
\item Push to sources for $(G/G',HG'/G')$, run the exact abelian algorithm of \cite{ImranIvanyos22}, and return generators of $HG'$.
\end{enumerate}
\end{algo}

\begin{proposition}[Computing $HG'$]\label{prop:hsmc}
Algorithm~\ref{alg:hsmc} is exact and returns generators of $HG'$. Let $\nu=\log_p|G|$, $e=\max(\{0\}\cup\{e_k:2\le k\le c\})$ and $W^*=\max_{\kappa\le c}W_\kappa(\nu)$. Each source for $(G,HG')$ produced in the procedure uses at most
\[
c\cdot\prod_{k=2}^{c}\prod_{r=1}^{k}\prod_{t=0}^{e_k-1}W_{\gcd(r,p-1)}(d_{k,t})\ \le\ c\cdot(W^*)^{e(c+2)(c-1)/2}
\]
oracle calls, and the running time is polynomial in $\ell$ and in this number.
\end{proposition}

\begin{proof}
We verify the hypotheses of Lemma~\ref{lem:conversion} at each pass through Step~3. Before the pass, $M$ is generated by $D_{k+1}$ and the elements $\mu_{b,r'}$ added earlier at depth $k$, and $R=\Ht M$. So $M\le R$, and $M$ is normal, since $D_{k+1}\le M\le D_k$ and $D_k/D_{k+1}$ is central in $\cP(G)/D_{k+1}$ by Lemma~\ref{lem:depth}(i). Moreover $\delta_\theta(M)=M$ and $\delta_\theta(R)=R$ by Lemmas~\ref{lem:interp} and \ref{lem:depth}(i),(v). The elements $z_j$ lie in $D_k$, so $Z/M$ is central in $\cP(G)/M$.

To see that $Z/M$ is elementary abelian, note first that $z_j^p=\mu_{b^p,r}$ exactly, with $b=b_{k,t,j}$, since $\mu_{b,r}(n)^p=(b^p)^{n^r}$. Next, $b\mapsto\mu_{b,r}D_{k+1}$ is a homomorphism $\gamma_k(G)\to D_k/D_{k+1}$ that is trivial on $\gamma_{k+1}(G)$: by Lemma~\ref{lem:depth}(ii),(iii),(v), $\varphi_k(\mu_{b,r})=(n\mapsto n^r\bar b)$ depends additively on $\bar b$, and $\varphi_k$ is injective modulo $D_{k+1}$. The image of $b^p$ lies in $p^{t+1}A_k$, which is generated by the images of the $b_{k,t',j'}$ with $t'>t$. Hence $z_j^p$ lies in the subgroup generated by $D_{k+1}$ and the elements $\mu_{b_{k,t',j'},r}$ with $t'>t$, which is contained in $M$. The rank of $Z/M$ is $d_{k,t}$, because in $V_{k,r}$ the images of the $z_j$ are independent modulo $p^{t+1}A_k$, and the components $V_{k,r'}$ are independent (Lemma~\ref{lem:depth}(iii)). By Lemma~\ref{lem:depth}(v), $\delta_s(z_j)=z_j^{s^r}$ exactly. The weights are found by Proposition~\ref{prop:weights} from $W_{\gcd(r,p-1)}(d_{k,t})$ labels.

After all steps, $M=D_2$, because for each $k$ the elements $\mu_{b,r}$, with $b$ running over the chosen bases and $1\le r\le k$, generate $D_k$ modulo $D_{k+1}$ (Lemma~\ref{lem:depth}(iii)). By Lemma~\ref{lem:bottom}, $\ker\varepsilon_1\le D_2\le R$ and $\varepsilon_1(\Ht D_2)=HG'$, so Lemma~\ref{lem:push} gives sources for $(G,HG')$. Steps~4 and~5 are those of \cite{ImranIvanyos24,ImranIvanyos22}, and every step is exact.

For the count, each pass through Step~3 multiplies the number of lifted sources per output by its arity, and each lifted source uses $c$ oracle calls (Lemma~\ref{lem:lift}). The number of passes is $\sum_{k=2}^ck\,e_k\le e(c+2)(c-1)/2$, and $W_\kappa$ is nondecreasing in $d$ with $d_{k,t}\le\nu$ and $\gcd(r,p-1)\le r\le c$.
\end{proof}

\section{Proofs of the main results}\label{sec:main}

\subsection{Proof of Theorem~\ref{thm:main}}\label{sec:mainproof}

\begin{lemma}[Descent without normalizers]\label{lem:descent}
Let $K$ be a finite nilpotent group of class at most $c$ and let $H\le K$. Put $K_0=K$ and $K_{i+1}=HK_i'$. For every $i\ge0$,
\[
 H\le K_{i+1}\le K_i,\qquad K_i\le H\gamma_{i+1}(K).
\]
In particular $K_c=H$, and equality $K_{i+1}=K_i$ at any earlier stage also implies $K_i=H$.
\end{lemma}

\begin{proof}
Since $K_i'$ is normal in $K_i$, induction gives $H\le HK_i'\le K_i$. The second inclusion holds at $i=0$. If $K_i\le H\gamma_{i+1}(K)$, work modulo $\gamma_{i+2}(K)$. The image of $\gamma_{i+1}(K)$ is central, so the commutator of two elements of $H\gamma_{i+1}(K)$ is the commutator of their $H$-components in this quotient. Hence $K_i'\le H'\gamma_{i+2}(K)$ and $K_{i+1}\le H\gamma_{i+2}(K)$. At $i=c$, $\gamma_{c+1}(K)=1$. The early stopping condition follows from \ref{G:frattini} applied to $K_i$.
\end{proof}

\begin{algo}[HSP in a $p$-group of class at most $c<p$ without normalizers]\label{alg:descent}
\emph{Input:} a black-box $p$-group $G$, a class bound $c<p$ and a source oracle for $H$. \emph{Output:} generators of $H$.
\begin{enumerate}[1.]
\item Put $K=G$.
\item For $i=1,\dots,c$, compute $T=\textsc{HSMC}(K)=HK'$ by Algorithm~\ref{alg:hsmc}, restricting the original sources to $K$; at round $i$ we have $K=K_{i-1}$ and $T=K_i$ in the notation of Lemma~\ref{lem:descent}. If $T=K$ or $i=c$, return the generators of $T$. Otherwise set $K=T$ and continue.
\end{enumerate}
\end{algo}

\begin{proof}[Proof of Theorem~\ref{thm:main}]
A nilpotent group is the direct product of its Sylow subgroups, and $H$ is the product of its intersections with them, so generators of the subgroups $H\cap G_p$ together generate $H$. The Sylow subgroups are computed by \ref{F:series}, and restriction gives sources for each Sylow subgroup $G_p$ with hidden subgroup $H\cap G_p$. For $p\le c$ we use \cite[Theorem~1]{ImranIvanyos24}, which applies because $p$ is bounded by the constant $c$; its proof uses the reduction of \cite[Proposition~1]{ImranIvanyos24}, for which Section~\ref{sec:reduction} gives a corrected and self-contained proof.

Let $p>c$ and apply Algorithm~\ref{alg:descent} to $G_p$. By Lemma~\ref{lem:descent} it returns $H\cap G_p$ after at most $c$ calls of \textsc{HSMC}, the procedure for the image modulo the commutator subgroup. In every round, $K$ is a subgroup of $G_p$, so it has class at most $c$ and exponent dividing $p^e$, and the factors of its lower central series have exponent at most $p^e$. By Proposition~\ref{prop:hsmc}, each source for $(K,HK')$ uses at most $c(W^*)^{e(c+2)(c-1)/2}$ calls of $U_H$, and the abelian algorithm in Step~5 of Algorithm~\ref{alg:hsmc} uses this source and its inverse polynomially often; the inverse costs the same number of calls of $U_H^{-1}$. Hence each round uses $\poly(\log|G|)$ oracle calls, where the degree depends only on $c$ and $e$, and time polynomial in $\ell$.
\end{proof}

\subsection{The Heisenberg group in full}\label{sec:example}

We follow Algorithms~\ref{alg:lift}, \ref{alg:convert}, \ref{alg:hsmc} and \ref{alg:descent} on the Heisenberg group of Example~\ref{ex:heis}, $p\ge3$, with the subgroup $H=\langle(1,0,1)\rangle=\{(x,0,x)\}$ of order $p$. It is not normal, since $(1,0,1)^{(0,1,0)}=(1,0,2)$.

\emph{Homogenization.} By Lemma~\ref{lem:interp}, $u=(a,b,z,w)\in\Ht$ if and only if $u(1)=(a,b,z)\in H$ and $u(2)=(2a,2b,2z+ab+w)\in H$, that is, $b=0$, $z=a$ and $w=0$. So $\Ht=\{(a,0,a,0)\}=\{\lambda_h:h\in H\}$, and $\Ht\cap D_2=1$.

\emph{First conversion ($k=2$, $r=1$).} We process $r=1$ first. Here $M=D_3=1$ and $Z=\langle\mu_{(0,0,1),1}\rangle=\langle\lambda_{(0,0,1)}\rangle=\{(0,0,z,0)\}$, on which $\delta_s$ acts by $s$. Since $\Ht\cap Z=1$, the labels range over all of $\Fp$. Here $\kappa=1$, and two labels suffice: $s_1y_1+s_2y_2=0$ has the nonzero solution $(y_2,-y_1)$, or $\mathbf e_1$ if $y_1=0$.

\emph{Second conversion ($k=2$, $r=2$).} Now $M=\{(0,0,z,0)\}$ and $Z=M\langle\mu_{(0,0,1),2}\rangle=D_2$. The element $\mu_{(0,0,1),2}=(0,0,1,2)$ is the sequence $n\mapsto(0,0,n^2)$, so $\delta_s$ acts on $Z/M$ by $s^2$. The weights solve one diagonal quadratic equation $s_1^2y_1+s_2^2y_2+s_3^2y_3=0$; here $\kappa=\gcd(2,p-1)=2$, and by Lemma~\ref{lem:rank-one} three labels suffice, with a deterministic solution by Fact~\ref{fact:vdW}. For example, for $p=5$ and labels $(1,1,1)$ one may take $\mathbf s=(1,2,0)$ (Example~\ref{ex:labels}).

\emph{Pushing.} The resulting sources are for $(\cP(G),\Ht D_2)$, and $\varepsilon_1(\Ht D_2)=HG'=\{(x,0,z)\}$. Pushing along $\varepsilon_1$ (Lemmas~\ref{lem:push} and~\ref{lem:bottom}) and then to $G/G'\cong\Fp^2$, the abelian algorithm returns $HG'$. Each source for $(G,HG')$ uses $c\cdot2\cdot3=12$ oracle calls.

\emph{Descent.} In Algorithm~\ref{alg:descent}, $K_1=HG'\cong\Fp^2$ is abelian, so all layers $A_k$ with $k\ge2$ are trivial, $\cP(K_1)\cong K_1$ (Example~\ref{ex:abelian}), no conversion is needed, and the abelian algorithm returns $HK_1'=H$. This is the second round, so the class bound $c=2$ lets the algorithm return $H$ immediately.

For comparison, the binary weights of \cite{ImranIvanyos24} need a zero-sum subsequence of labels in $\Fp$ at each of the two steps. When all labels equal $1$, the shortest zero-sum subsequence has length $p$, so on such label sequences the binary method needs $p$ sources where the weighted method needs at most three.

\subsection{Normalizers in black-box \texorpdfstring{$p$}{p}-groups}\label{sec:normalizer}

To prove Theorem~\ref{thm:all} we use a reduction to semi-elementary sections. The idea, from \cite[Proposition~1]{ImranIvanyos24}, is to compute $H$ through quotients $K/H_0$ of subgroups, where $H_0\le H$ is a known normal subgroup of $K$, chosen so that $K/H_0$ is semi-elementary. In semi-elementary groups the lower central factors are elementary abelian by \ref{G:tensor}, so Algorithm~\ref{alg:hsmc} runs with all $e_k=1$, and its cost no longer depends on the exponent of $G$. To keep $H_0$ normal, the reduction takes $K$ inside the normalizer of $H_0$, and we first give an algorithm for normalizers.

\begin{lemma}[Kernels]\label{lem:kernel}
Let $\Delta=\langle \mathcal S\rangle$ be a black-box $p$-group and $\psi\colon\Delta\to\Fp^d$ a homomorphism whose values on given elements can be computed. Then generators of $\ker\psi$ can be computed deterministically with $\poly(|\mathcal S|,d,\log|\Delta|)$ group operations, membership tests and evaluations of $\psi$.
\end{lemma}

\begin{proof}
Process the generators in order and keep a subset $B\subseteq \mathcal S$ whose values are linearly independent. For a generator $s$ whose value is a combination $\psi(s)=\sum_{b\in B}\alpha_b\psi(b)$ of earlier ones, put $w_s=s\prod_{b\in B}b^{-\alpha_b}$. Let $X$ consist of the elements $w_s$, the powers $b^p$ and the commutators $[b,b']$ $(b,b'\in B)$, and let $N_0$ be the normal closure of $X$ in $\Delta$, computed by the closure procedure of Section~\ref{sec:prelim}. All elements of $X$ lie in $\ker\psi$, so $N_0\le\ker\psi$. Modulo $N_0$ every generator is a product of elements of $B$, the elements of $B$ commute, and their $p$-th powers are trivial; so $\Delta/N_0$ is elementary abelian of order at most $p^{|B|}$. Since $\psi$ maps $\Delta$ onto a space of dimension $|B|$, $|\Delta:\ker\psi|=p^{|B|}$, and hence $N_0=\ker\psi$.
\end{proof}

\begin{lemma}[Affine stabilizers]\label{lem:affine}
Let $\Delta=\langle \mathcal S\rangle$ be a black-box $p$-group acting on $\mathcal W=\Fp^d$ from the right by affine maps $\chi\mapsto\chi^g=\Lambda_g\chi+\mathbf t_g$, so that $\Lambda_{gh}=\Lambda_h\Lambda_g$ and $\mathbf t_{gh}=\Lambda_h\mathbf t_g+\mathbf t_h$ for all $g,h\in\Delta$, where $\Lambda_g\in\mathrm{GL}_d(\Fp)$ and $\mathbf t_g\in\Fp^d$ can be computed for every $g\in\Delta$. Then the stabilizer of $0\in\mathcal W$ can be computed with $\poly(|\mathcal S|,d,\log|\Delta|)$ group operations, membership tests and evaluations of $g\mapsto(\Lambda_g,\mathbf t_g)$.
\end{lemma}

\begin{proof}
Since $\Delta$ is a $p$-group, the linear parts $\Lambda_g$ form a $p$-subgroup of $\mathrm{GL}(\mathcal W)$ and hence act unipotently, so $[\mathcal U,\Delta]=\sum_g(\Lambda_g-1)\mathcal U$ is a proper subspace of every nonzero $\Delta$-invariant subspace $\mathcal U$. Put $\mathcal W_0=\mathcal W$ and let $\mathcal W_{j+1}$ be the smallest $\Delta$-invariant subspace containing $(\Lambda_s-1)\mathcal W_j$ for all $s\in \mathcal S$; it is computed by closing under the $\Lambda_s$. The identities $\Lambda_{gh}-1=\Lambda_h(\Lambda_g-1)+(\Lambda_h-1)$ and $\Lambda_{g^{-1}}-1=-\Lambda_{g^{-1}}(\Lambda_g-1)$ show that $(\Lambda_g-1)\mathcal W_j\subseteq\mathcal W_{j+1}$ for all $g\in\Delta$, so $\mathcal W_{j+1}=[\mathcal W_j,\Delta]$, and $\mathcal W=\mathcal W_0>\mathcal W_1>\dots>\mathcal W_{d'}=0$ with $d'\le d$.

Put $\Delta_0=\Delta$ and $\Delta_{j+1}=\{g\in\Delta_j:\mathbf t_g\in\mathcal W_{j+1}\}$. For $g,h\in\Delta_j$ we have $\mathbf t_{gh}=\Lambda_h\mathbf t_g+\mathbf t_h\equiv\mathbf t_g+\mathbf t_h\pmod{\mathcal W_{j+1}}$, since $\mathbf t_g\in\mathcal W_j$ and $(\Lambda_h-1)\mathcal W_j\subseteq\mathcal W_{j+1}$. Hence $g\mapsto\mathbf t_g+\mathcal W_{j+1}$ is a homomorphism $\Delta_j\to\mathcal W_j/\mathcal W_{j+1}$ with kernel $\Delta_{j+1}$, which Lemma~\ref{lem:kernel} computes. Finally $\Delta_{d'}=\{g:\mathbf t_g=0\}$ is the stabilizer of $0$.
\end{proof}

\begin{proposition}[Normalizers]\label{prop:normalizer}
Let $K$ be a black-box $p$-group, with $p$ arbitrary, and $H_0\le K$, both given by generators. Then $N_K(H_0)$ can be computed exactly by Algorithm~\ref{alg:normalizer} in time polynomial in $\ell$ and the numbers of given generators.
\end{proposition}

\begin{algo}[\textsc{Normalizer}$(K,H_0)$]\label{alg:normalizer}
\emph{Input:} a black-box $p$-group $K$ and a subgroup $H_0$. \emph{Output:} generators of $N_K(H_0)$.
\begin{enumerate}[1.]
\item Compute a central series $K=Z_0>Z_1>\dots>Z_t=1$ with $|Z_i:Z_{i+1}|=p$, by refining the $\gamma_k(K)$ with \ref{F:abelian}.
\item Put $\Delta=K$.
\item For $i=0,\dots,t-1$, keeping the invariant $\Delta=N_K(H_0Z_i)$:
\begin{enumerate}[(a)]
\item put $X=H_0Z_i$ and $Y=H_0Z_{i+1}$, and if $Z_i\le Y$ or $Y=Z_{i+1}$, continue with the next $i$;
\item choose $z\in Z_i\setminus Y$; compute $\Phi(Y)Z_{i+1}=Y'\langle s^p:s\in \mathcal S_Y\rangle Z_{i+1}$, where $\mathcal S_Y$ is the given generating set of $Y$, and elements $y_1,\dots,y_d\in Y$ whose images form a basis of $Y/\Phi(Y)Z_{i+1}$;
\item for $g\in\Delta$ write $y_k^g=\tau_kz^{\zeta_k}$ with $\tau_k\in Y$ and $\zeta_k\in\Fp$, let row $k$ of $T_g$ be the coordinates of $\tau_k$ in $Y/\Phi(Y)Z_{i+1}$ in the chosen basis, and put $\Lambda_g=T_g^{-1}$ and $\mathbf t_g=T_g^{-1}\boldsymbol\zeta$, where $\boldsymbol\zeta=(\zeta_1,\dots,\zeta_d)^{\mathsf T}$;
\item replace $\Delta$ by the stabilizer of $0$ under the affine action $\chi\mapsto\Lambda_g\chi+\mathbf t_g$ (Lemma~\ref{lem:affine}).
\end{enumerate}
\item Return $\Delta$.
\end{enumerate}
\end{algo}

\begin{proof}
A central series with factors of order $p$ is obtained by refining the lower central series: every subgroup between $\gamma_{k+1}(K)$ and $\gamma_k(K)$ is normal, and \ref{F:abelian} gives a basis of $\gamma_k(K)/\gamma_{k+1}(K)$ along which to refine. We show that $\Delta=N_K(H_0Z_i)$ after the first $i$ iterations of Step~3; for $i=t$ this is $N_K(H_0)$. Initially $\Delta=K=N_K(H_0Z_0)$.

Let $\Delta=N_K(X)$ with $X=H_0Z_i$ and $Y=H_0Z_{i+1}$. If $Z_i\le Y$ then $X=Y$ and there is nothing to do; if $Y=Z_{i+1}$, then $Y$ is normal in $K$ and $\Delta$ is unchanged. Otherwise $Z_i\cap Y=Z_{i+1}$ and $|X:Y|=p$. Work modulo $Z_{i+1}$, which is normal in $K$, and write bars for images. Then $\bar Z=\bar Z_i=\langle\bar z\rangle$ has order $p$ and is central in $\bar K$, and $\bar X=\bar Y\times\bar Z$; in particular $Y$ is normal in $X$ and $X/Y\cong\Fp$. An element $g\in\Delta$ normalizes $X$ and $Z_i$ and fixes $\bar Z$ pointwise, so $\bar Y^g$ is a subgroup of $\bar X$ of index $p$ with $\bar Y^g\cap\bar Z=(\bar Y\cap\bar Z)^g=1$, that is, a complement of $\bar Z$ in $\bar X$. The complements of $\bar Z$ are exactly the subgroups $C_\chi=\{y\chi(y):y\in\bar Y\}$ with $\chi\in\Hom(\bar Y,\bar Z)$: projection along the central subgroup $\bar Z$ maps a complement isomorphically onto $\bar Y$. Since $\bar Z$ has order $p$, $\Hom(\bar Y,\bar Z)\cong\Hom(\bar Y/\Phi(\bar Y),\Fp)=\mathcal W\cong\Fp^d$, with coordinates given by the values on $y_1,\dots,y_d$.

For $g\in\Delta$ and $y\in\bar Y$ write $y^g=\tau_g(y)\zeta_g(y)$ with $\tau_g(y)\in\bar Y$ and $\zeta_g(y)\in\bar Z$. Since $\bar Z$ is central, $C_\chi^g=\{\tau_g(y)\,\zeta_g(y)\chi(y)\}$, so $C_\chi^g=C_{\chi^g}$ with $\chi^g\circ\tau_g=\zeta_g+\chi$. Here $\tau_g$ is an automorphism of $\bar Y$, being the map induced by conjugation on $\bar X/\bar Z\cong\bar Y$. Write the values of each character as a column. Evaluating $\chi^g\circ\tau_g=\zeta_g+\chi$ at the basis elements gives $T_g\chi^g=\boldsymbol\zeta+\chi$. Thus $\chi^g=T_g^{-1}(\chi+\boldsymbol\zeta)$, an affine action with $\Lambda_g=T_g^{-1}$ and $\mathbf t_g=T_g^{-1}\boldsymbol\zeta$; it is a right action because $C^{gh}=(C^g)^h$. Now $g$ normalizes $Y$ if and only if $\bar Y^g=\bar Y=C_0$, that is, $\mathbf t_g=0$. Since $N_K(Y)$ normalizes $YZ_i=X$, we have $N_K(Y)=N_\Delta(Y)$, the stabilizer of $0$, which Lemma~\ref{lem:affine} computes. The exponent $\zeta_k$ is the coordinate of $y_k^gY$ in $X/Y\cong\Fp$ with respect to $zY$, and $\tau_k=y_k^gz^{-\zeta_k}$; both, and the coordinates of $\tau_k$ modulo $\Phi(Y)Z_{i+1}$, are computed exactly by \ref{F:quotient} and \ref{F:abelian}. Modulo $Y'$ the group $Y$ is abelian, so $\Phi(Y)=Y'\langle s^p:s\in \mathcal S_Y\rangle$.

There are $t\le\log_p|K|$ steps, each with at most $d\le\log_p|K|$ kernel computations.
\end{proof}

\subsection{Reduction to semi-elementary sections}\label{sec:reduction}

\begin{remark}[Computing $\Omega_1$]\label{rem:omega}
In the reduction we need, for $P\trianglelefteq K$ with $K/P$ abelian, the subgroup $L$ with $L/P=\Omega_1(K/P)$. For a member $gP$ of a generating set of order $p^a>1$, the procedure in the proof of \cite[Proposition~1]{ImranIvanyos24} selects $g^{p^{a-1}}P$. These elements can generate a proper subgroup of $\Omega_1(K/P)$. For example, $K=\Z/p^2\times\Z/p$ with $P=0$ is generated by $(1,1)$ and $(1,0)$, whose $p$-th multiples both equal $(p,0)$, while $\Omega_1(K)=\langle(p,0),(0,1)\rangle$ has order $p^2$. Instead we use \ref{F:abelian}: if $K/P=\bigoplus_i\langle x_iP\rangle$ with $x_iP$ of order $p^{a_i}$, then $L=P\langle x_i^{p^{a_i-1}}:a_i\ge1\rangle$. This corrects the corresponding step in the proof of \cite[Proposition~1]{ImranIvanyos24}; the rest of that proof is unaffected.
\end{remark}

\begin{algo}[\textsc{Reduce}: HSP in a $p$-group via semi-elementary sections; cf.~{\cite[Proposition~1]{ImranIvanyos24}}]\label{alg:reduce}
\emph{Input:} a black-box $p$-group $G$, a source oracle for $H$, and a routine \textsc{HSMC} for semi-elementary groups. \emph{Output:} generators of $H$.
\begin{enumerate}[1.]
\item Put $H_0=1$.
\item If $H_0=G$, return $H_0$. Otherwise put $K=\textsc{Normalizer}(G,H_0)$ (Proposition~\ref{prop:normalizer}).
\item Repeat the following.
\begin{enumerate}[(a)]
\item If $K=H_0$, return $H_0$.
\item Put $P=K'H_0$. If $K/P$ is not elementary abelian, replace $K$ by the subgroup $L$ with $L/P=\Omega_1(K/P)$ (Remark~\ref{rem:omega}) and go back to Step~3(a).
\item Otherwise obtain sources for $(K/H_0,(H\cap K)/H_0)$ by restriction and pushing, and let $T$ be the preimage of $\textsc{HSMC}(K/H_0)$ (generated by $H_0$ together with the coset representatives returned under \ref{F:quotient}), so that $T=(H\cap K)K'$.
\item If $T=K$, put $H_0=K$ and go to Step~2. Otherwise replace $K$ by $T$ and go back to Step~3(a).
\end{enumerate}
\end{enumerate}
\end{algo}

\begin{proposition}[{cf.~\cite[Proposition~1]{ImranIvanyos24}}]\label{prop:reduce}
Algorithm~\ref{alg:reduce} returns $H$. It makes at most $(\log_p|G|)^2$ calls of \textup{\textsc{HSMC}}, each on a semi-elementary quotient $K/H_0$ of a subgroup $K\le G$ of class at most that of $G$, given sources for $(K/H_0,(H\cap K)/H_0)$, and otherwise uses exact computations polynomial in $\ell$.
\end{proposition}

\begin{proof}
We show that the following hold whenever Step~3(a) is reached: (I1) $H_0\le H$; (I2) $H_0\le K$ and $H_0$ is normal in $K$; (I3) if $H_0<H$ then $H_0<H\cap K$.

On entering Step~3 from Step~2, $K=N_G(H_0)$, so (I2) holds, and (I1) holds by induction. If $H_0<H$, then $H_0<N_H(H_0)$ by \ref{G:frattini}, and $N_H(H_0)\le H\cap K$, which gives (I3).

If $K=H_0$, then by (I3) $H=H_0$, and the output is correct.

Let $P=K'H_0$; it is a normal subgroup of $K$ by (I2), and $K/P$ is abelian. Suppose $K/P$ is not elementary abelian and $L/P=\Omega_1(K/P)$. Then $H_0\le P\le L<K$, so (I2) holds for $L$. If $H_0<H$, then $H_0<H\cap K$ by (I3), so $(H\cap K)/H_0$ is a nontrivial $p$-group and contains an element $xH_0$ of order $p$; the image of $x$ in $K/P$ has order dividing $p$, so $x\in L$, $x\in H$ and $x\notin H_0$. Hence (I3) holds for $L$.

Suppose $K/P$ is elementary abelian. Then $S=K/H_0$ satisfies $S/S'\cong K/K'H_0$, so $S$ is semi-elementary, of class at most that of $G$. Restriction from $G$ to $K$ and pushing from $K$ to $K/H_0$, which is allowed since $H_0\le H\cap K$ is normal in $K$, give sources for $(S,(H\cap K)/H_0)$. \textsc{HSMC} returns $((H\cap K)/H_0)S'$, whose preimage is $T=(H\cap K)K'H_0=(H\cap K)K'$, since $H_0\le H\cap K$. If $T=K$, then $H\cap K=K$ by \ref{G:frattini}, so $K\le H$. By (I3) and $K\ne H_0$, the new $H_0=K$ is strictly larger and satisfies (I1). Otherwise the new $K=T$ satisfies (I2), as $H_0\le T$, and (I3), as $H\cap T=H\cap K$.

Let $\nu=\log_p|G|$. Every repetition of Step~3 either returns, goes back to Step~2, or replaces $K$ by a proper subgroup. Every return to Step~2 enlarges $H_0$, so Step~2 is visited at most $\nu+1$ times, and the algorithm returns $H_0=G=H$ there unless it has returned earlier. At most $\nu$ of these visits continue into Step~3, since $|H_0|$ then runs through distinct powers of $p$ below $p^\nu$. Within one visit, every call of \textsc{HSMC} except the last replaces $K$ by a proper subgroup, so there are at most $\nu$ calls per visit and at most $\nu^2$ in total. The remaining computations are \ref{F:membership}--\ref{F:superposition} and Proposition~\ref{prop:normalizer}.
\end{proof}

\subsection{Proof of Theorem~\ref{thm:all}}

\begin{proof}[Proof of Theorem~\ref{thm:all}]
As in the proof of Theorem~\ref{thm:main}, it suffices to treat each Sylow subgroup $G_p$ with the hidden subgroup $H\cap G_p$. For $p\le c$ we use \cite[Theorem~1]{ImranIvanyos24}, whose proof is Proposition~\ref{prop:reduce} with the zero-sum version of \textsc{HSMC} from \cite[Proposition~2 and Theorem~2]{ImranIvanyos24}.

For $p>c$ we run Algorithm~\ref{alg:reduce} on $G_p$, with Algorithm~\ref{alg:hsmc} as \textsc{HSMC}, and compute the normalizers by Proposition~\ref{prop:normalizer}. Each section $S=K/H_0$ is a black-box $p$-group by \ref{F:quotient}, of class at most $c<p$, and it is semi-elementary, so its lower central factors are elementary abelian by \ref{G:tensor}. Hence Proposition~\ref{prop:hsmc} applies with $e\le1$. Restriction and pushing turn one source for $(G,H)$ into one source for $(S,(H\cap K)/H_0)$ without oracle calls, and the ranks satisfy $d_{k,t}\le\log_p|S|\le\log_p|G_p|$. Since $W_\kappa$ is nondecreasing, each source for the image of $(H\cap K)/H_0$ modulo $S'$ uses at most
\[
c\cdot(W^*)^{(c+2)(c-1)/2},\qquad W^*=\max_{\kappa\le c}W_\kappa(\log_p|G_p|),
\]
calls of $U_H$, independently of the exponent of $G_p$. A full \textsc{HSMC} call uses this source and its inverse polynomially often in the abelian algorithm, and each inverse costs the same number of calls of $U_H^{-1}$. By Proposition~\ref{prop:reduce} there are at most $(\log_p|G_p|)^2$ calls of \textsc{HSMC}. Summing over the primes dividing $|G|$ gives $\poly(\log|G|)$ calls of $U_H$ and $U_H^{-1}$ in total. All steps are exact and take time polynomial in $\ell$ for fixed $c$.
\end{proof}

\section{Concluding remarks and open problems}\label{sec:remarks}

The polynomial-sequence lift replaces the search for automorphisms of $G$ that nearly preserve the hidden subgroup by dilations of a larger group $\cP(G)$, which preserve every lifted subgroup $\Ht$ and act by scalars on explicit layers. Together with the deterministic diagonal-equation solver of Ivanyos and Santha, this gives exact algorithms for nilpotent groups of every fixed class with arbitrary supplied primes, with query bounds whose degree depends only on the class.

The hypothesis $p>c$ enters only at one point. Periodicity survives for small primes: if $\exp(G)=p^a$ and $N'=p^{a+v_p(c!)}$, then for $1\le i\le c$ the integer $i!\bigl(\binom{n+N'}i-\binom ni\bigr)$ is divisible by $N'$, so every Taylor factor has period $N'$, and dilation by each unit is still an automorphism of a finite group. For example, $\binom n3$ modulo $3$ has least period $9$, and in $\mathrm{UT}_4(\F_3)$ the sequence $\beta_{g,3}$ for a nonidentity $g\in\gamma_3$ has period $9$, which is also the exponent of this group. What fails is Lemma~\ref{lem:depth}(iii), the passage from binomial to monomial coordinates: factorials can fail to be units, and the functions $n$ and $n^p$ already coincide modulo $p$. For these primes our algorithm therefore uses the zero-sum method of \cite{ImranIvanyos24}, which is efficient because $p\le c$ is bounded.

The most natural question concerns the degree of the query bound. For exponent $p$, the conversion at depth $k$ treats the weights $1,\dots,k$ separately, so each weight $r\ge2$ is treated again at every depth $k\ge r$, and the degree of the bound in Theorem~\ref{thm:all} grows like $\sum_{k=2}^c\sum_{r\le k}a(r)=O(c^3\log c)$. For $p>c$, consider the subgroups $F_r=\langle\mu_{b,s}:r\le s\le c,\ b\in\gamma_s(G)\rangle$ of $\cP(G)$. Do they form an effective central filtration, with each quotient $F_r/F_{r+1}$ an elementary abelian layer on which dilations have weight $r$? A positive answer would need only one conversion for each weight, reducing the degree to $O(c^2\log c)$. To obtain a direct algorithm for the hidden subgroup, one would also need a way to recover $H$ from the image of $\Ht$ in $\cP(G)/F_2$.

A second question concerns higher exponents. At exponent $p^e$, refinement by powers of $p$ introduces a separate cost. Already for $G=\mathrm{UT}_3(\Z/p^e\Z)$ with $p>2$, the weight-two sequences $n\mapsto z^{n^2}$ for $z\in G'$ form a cyclic group of order $p^e$, as evaluation at $1$ shows; its $p$-power filtration has $e$ nontrivial layers, and the arities of successive conversions multiply. Theorem~\ref{thm:all} avoids this cost through semi-elementary sections and normalizers. Is there an exponent-independent bound without normalizers, along the lines of Theorem~\ref{thm:main}?

Finally, the bounds are polynomial for every fixed class, but their degree and constants grow with $c$, mainly through the arity of the diagonal-equation solver. If all prime divisors of $|G|$ exceed $c$, tracking this growth through \eqref{eq:Wbound}, Proposition~\ref{prop:hsmc} and the proof of Theorem~\ref{thm:all} gives $2^{O(c^4\log^2c)}(\log|G|)^{O(c^3\log c)}$ oracle calls. If the solver of \cite{IS17} runs in time polynomial in $m$ and $\log p$ with degree independent of $\kappa$, then the total running time is $\poly(\ell)\,2^{O(c^4\log^2c)}(\log|G|)^{O(c^3\log c)}$. When $c=(\log\log|G|)^{O(1)}$ and $\ell=\poly(\log|G|)$, this is quasi-polynomial in $\log|G|$, which improves, in this range and with an exact algorithm, on the subexponential bound available for all solvable groups through \cite[Theorem~4.18]{FIMSS14} and Kuperberg's algorithm \cite{Kuperberg05}. Better arity bounds for systems of diagonal equations of degree $\kappa$ \cite{IS17} would improve the degree directly.

Removing the dependence on the class altogether seems out of reach. The dihedral group $D_{2^n}$ is a $2$-group of class $n-1$, so a polynomial-time, or even quasi-polynomial-time, algorithm for nilpotent groups of unbounded class would solve the dihedral hidden subgroup problem for orders $2^n$, for which the best known algorithms take time $2^{O(\sqrt n)}$ \cite{Kuperberg05}. In $D_{2^n}$ the centre has order $2$, so a conversion through central layers cancels one bit of the labels at a time, while Kuperberg's sieve combines labels, known only up to sign, in the non-central cyclic subgroup of index $2$. Combining exact conversions on central layers with such sieves on non-central abelian sections might give a uniform, and possibly exact, subexponential algorithm for nilpotent groups of arbitrary class.

\section*{Declaration on the use of AI tools}
The authors used Claude Opus 5.5 in conversations to assist with finding suitable references, exploring proof strategies, and generating several explicit examples in Section \ref{sec:cover}. All mathematical results, proofs and claims were verified by the authors, who take full responsibility for the content of this paper.

\bibliographystyle{alpha}
\bibliography{ref}
\end{document}